\documentclass[a4paper,12pt]{article}

\usepackage[margin=1in,includeheadfoot]{geometry}

\usepackage{setspace}
\usepackage[utf8]{inputenc}   
\usepackage[T1]{fontenc}      
\usepackage{amsmath,mathtools,amsthm,etoolbox}
\usepackage{newtxtext,newtxmath} 
\usepackage[scaled=0.5]{helvet} 
\usepackage{inconsolata}         

\usepackage{graphicx,xcolor}
\usepackage{tikz-network}
\usepackage{subcaption}  
\usepackage{natbib}
\usepackage[hidelinks]{hyperref}
\newcommand{\Para}[1]{\paragraph{#1.}}

\newtheorem{prop}{Proposition}
\newtheorem{lemma}{Lemma}
\newtheorem{cor}{Corollary}

\theoremstyle{definition}
\newtheorem{define}{Definition}

\newtheorem{example}{Example}
\AtEndEnvironment{example}{\qed}

\title{\textbf{Optimal Transparency in Graphon Games}}
\author{Kota Murayama\thanks{Email: kotamurayama.work@gmail.com.
    An earlier version of this paper appeared as a chapter of my Ph.D. dissertation, submitted to Northwestern University in 2020.
    I am deeply grateful to my advisors, Asher Wolinsky, Alessandro Pavan, and Jeffrey Ely, for their guidance and continued encouragement.
    I also thank Piotr Dworczak, Yingni Guo, Bruno Strulovici, Harry Pei, Pinchuan Ong, Toomas Hinnosaar, Takashi Ui, Faruk Gul, Arjada Bardhi, Eddie Dekel, Matthew Jackson, Ben Golub, Tomasz Strzalecki, Hideshi Itoh, Kohei Kawamura, Daisuke Hirata, Shintaro Miura, and seminar and conference participants for helpful comments and suggestions.
    I used Codex to help organize the exposition and check the proofs for errors.
    This research was partially supported by a grant from the Research Grants Council of the Hong Kong Special Administrative Region, China (Project No.~CUHK~24621822).}\\[0.5em]
    The Chinese University of Hong Kong}
\date{\today}
\newcommand{\Keywords}[1]{\par\medskip\noindent\textbf{Keywords:} #1}

\begin{document}

\maketitle

\begin{abstract}
This paper studies optimal transparency in a graphon extension of the beauty contest model.
Agents may differ in whose forecasts they wish to match and how strongly.
A policymaker maximizes aggregate forecast accuracy by choosing the precision of her announcement and who receives it.
When disclosure must be public, she should either release her signal at full precision (without adding noise) or withhold it altogether.
Full precision is optimal if and only if mean squared Katz--Bonacich centrality is at most one.
For any positive average coordination motive, the same sufficiently noisy public signal can improve aggregate forecast accuracy in one network and reduce it in another.
When the policymaker can choose whom to inform, every optimal policy uses full precision.
The remaining problem resembles the key-player problem of \citet{BallesterCalvoArmengolZenou2006}.
I characterize optimal targeting using agents' marginal contributions to mean squared centrality.
In particular, it can be optimal to inform all agents whose forecasts deteriorate under public disclosure while excluding some whose forecasts improve.
\end{abstract}

\newpage
\section{Introduction}
Those who make the best use of information need not be the best people to inform.
Consider a central bank deciding which analysts should receive its inflation projection.
Some analysts, the \emph{leaders}, care only about the accuracy of their forecasts.
The remaining analysts, the \emph{followers}, also care about how closely their forecasts match those of the leaders.
Followers outnumber leaders and all place the same weight on matching each leader's forecast.
How followers use the projection depends on whether leaders receive it as well.

When only followers receive the projection, leaders rely on their own private information about inflation.
The best way for followers to match the leaders' forecasts is then to predict inflation as accurately as possible.
When leaders also receive the projection, followers anticipate that it will influence the leaders' forecasts.
The same projection now tells followers more about the leaders' forecasts but no more about inflation.
To match those forecasts, followers give the projection more weight than they would if they cared only about accuracy.

Extending access to a small fraction of leaders improves aggregate forecast accuracy.
As more leaders receive the projection, however, followers rely more heavily on it.
The loss in followers' forecast accuracy may eventually outweigh the gain to newly informed leaders.
Informing followers has no such effect because no one wishes to match their forecasts.
To maximize aggregate forecast accuracy, the bank may choose to inform all followers but only some leaders.
Notably, leaders are the ones who make the best use of the projection from the central bank's perspective.

This paper studies optimal transparency in a beauty contest model where agents differ in their coordination motives.
A directed, weighted \emph{graphon} specifies whose forecasts each agent wishes to match and how strongly.
It plays the same role for a continuum of agents as an adjacency matrix does in a finite network.
The same agent can be a follower of some and a leader to others.
The model accommodates any finite number of homogeneous groups and also allows coordination motives to vary continuously across agents.

Agents simultaneously forecast a common fundamental using equally precise private signals and any information they receive from a policymaker.
The policymaker seeks to maximize aggregate forecast accuracy.
Before observing her signal, she publicly commits to an information policy.
She can add noise to her signal, restrict access to selected agents, or both.
Central banks, for example, can hold closed briefings for selected analysts before publication or share information through restricted databases.%
\footnote{Until 2016, the Reserve Bank of New Zealand used such briefings to share its inflation projections with financial market analysts \citep{DrewKaragedikli2008,RBNZ2016}.
In 2014, crowdfunding platforms became eligible to access the Banque de France's corporate credit ratings \citep{BanqueDeFrance2016}.}

As a benchmark, I first study the optimal precision of public announcements.
The policymaker should either release her signal at full precision (i.e., add no noise) or withhold it altogether.
Full precision is optimal if and only if \emph{mean squared centrality} (MSC) is at most one.
MSC is the average of agents' squared Katz--Bonacich centralities in the network of coordination motives.%
\footnote{An agent's centrality depends on how strongly he wishes to coordinate and on the centrality of those whose forecasts he wishes to match.
The discount factor here is the relative precision of private information.}
To coordinate with others, an agent places more weight on the public signal than he would if he cared only about forecast accuracy.
This \emph{excess sensitivity} is proportional to his centrality, and the resulting loss in accuracy is proportional to his squared centrality.
MSC gives the ratio of the aggregate loss from excess sensitivity to the gain that disclosure would yield in the absence of coordination motives.

How much does the policymaker need to know about the network to determine whether MSC exceeds one?
If her signal is at least as precise as agents' private signals, she should release it regardless of the network.
In the symmetric model of \citet{MorrisShin2002}, a sufficiently weak coordination motive also guarantees a gain from disclosure regardless of signal precisions.
With heterogeneous coordination motives, withholding a sufficiently noisy signal can be optimal even when coordination motives are arbitrarily weak on average.
A low average can conceal a small but highly cohesive group whose members would rely too heavily on the public signal to match one another's forecasts.

When the policymaker can choose whom to inform, every optimal policy uses full precision.
She can always improve on no disclosure by sharing her signal with a sufficiently small group.
Public disclosure, however, need not be optimal even when it improves everyone's forecast accuracy relative to no disclosure.
Withholding the signal from some agents then makes their forecasts less accurate but mitigates excess sensitivity among those who wish to match their forecasts.
The gain in forecast accuracy among the remaining receivers can outweigh the loss among those excluded.

With public disclosure as the benchmark, the total information gain forgone depends only on how many agents the policymaker excludes.
The reduction in the aggregate loss from excess sensitivity depends also on whom she excludes.
Among groups of equal size, she prefers to exclude the one that contributes most to this loss.
This parallels the key-player problem of \citet{BallesterCalvoArmengolZenou2006}, in which intercentrality measures the fall in aggregate centrality when an agent is removed from a finite network.

In my model, the analogue of intercentrality is an agent's \emph{marginal contribution to MSC}.
It captures both his own squared centrality and the marginal effect of informing him on the squared centralities of others.
Both components depend on who else receives the signal.
I show that public disclosure is optimal if and only if almost every agent's marginal contribution to MSC under that policy is at most one.
The effect on others alone can exceed one even when the agent's Katz--Bonacich centrality is zero.
It may thus be optimal to withhold the signal from some agents who would use it efficiently.

When public disclosure is suboptimal, the policymaker must inform almost every agent whose marginal contribution to MSC under that policy is below one.
Withholding the signal from others cannot increase this measure.
For networks with finitely many types, I derive necessary conditions for the optimal receiver share within each type.
These conditions are also sufficient when coordination motives within types are strong enough relative to those across types.%
\footnote{Formally, this result holds if the symmetric part of the matrix of normalized coordination weights is positive semidefinite.}
Under any optimal policy, the marginal contribution to MSC equals one for almost every agent in each partially informed type.

The policymaker may even prioritize agents whose forecasts deteriorate under public disclosure.
Suppose the leaders in the opening example also wish to match one another's forecasts.
Informing leaders now imposes a larger negative externality on followers.
Relative to no disclosure, public disclosure can improve every leader's forecast and worsen every follower's.
Excluding all followers would then improve aggregate accuracy without affecting leaders' forecasts.
The optimal policy, however, informs all followers and only some leaders.
Restricting leaders' access mitigates followers' excess sensitivity enough to turn their losses into gains.

\Para{Related Literature}
This paper contributes to the literature on the
social value of public information.
In their seminal paper, \citet{MorrisShin2002}
introduce a beauty contest model in which more
precise public information can reduce aggregate
forecast accuracy.
\citet{AngeletosPavan2007} and \citet{UiYoshizawa2015}
study when more precise public information lowers
welfare in more general symmetric linear--quadratic
Gaussian games.
Other extensions allow for a policy instrument
that directly affects agents' payoffs
\citep{JamesLawler2011}, endogenous acquisition
of private information
\citep{ColomboFemminisPavan2014},
and learning about a persistent fundamental
\citep{HuoPedroni2020}.

I depart from the symmetric models in this
literature by allowing coordination motives to
vary across pairs of agents.
This departure qualitatively changes the implications
for optimal disclosure.
For instance, in \citet{MorrisShin2002}, a sufficiently
weak coordination motive guarantees a welfare gain
from public disclosure regardless of signal precisions.
With heterogeneous coordination motives, public
information can be detrimental even when coordination
motives are arbitrarily weak on average.
The policymaker may benefit from acquiring
more detailed information about who wishes to
coordinate with whom.

My analysis is closest to that of
\citet{CornandHeinemann2008}, who show that the
policymaker should use full precision but may
limit the fraction of agents who receive her signal.
\citet{MiyashitaUi2024} and \citet{SmolinYamashita2026}
show that revealing the state to a subset of agents
can be optimal even under unrestricted information
design in symmetric linear--quadratic games.
By symmetry, replacing one group of receivers
with another of the same size leaves the
policymaker's payoff unchanged in all three models.
I show that, for any graphon, every optimal policy
uses full precision.
In the opening example, informing followers first
maximizes aggregate forecast accuracy for any
given mass of receivers.

Recent work examines how network heterogeneity
affects the use and social value of information.
\citet{MyattWallace2019} show that agents with
stronger incentives to coordinate may place
greater weight on relatively public signals.
\citet{Murayama2026} studies whether stronger
incentives to coordinate also raise the social
value of public information.
I depart from these studies in two respects.
First, coordination is privately desirable
but has no direct social value in my model.
Second, I study how the policymaker can mitigate
the resulting distortion in information use
by choosing whom to inform.

My analysis of targeted disclosure is also related
to the literature on network interventions.
In finite networks, policymakers can influence
agents' behavior by changing their incentives
\citep{GaleottiGolubGoyal2020} or their links
\citep{SunZhaoZhou2023}.
In the key-player problem of
\citet{BallesterCalvoArmengolZenou2006}, the
policymaker chooses one agent to remove from the
network.
\citet{BallesterCalvoArmengolZenou2010} extend
the analysis to the key-group problem, in which
she chooses a group of a given size to remove.
In my model, the policymaker leaves the network
intact and jointly chooses the precision of her
announcement and the size and composition of
the group that receives it.
I study this problem in a graphon game, drawing
on the framework of \citet{PariseOzdaglar2023}.
In other applications of graphons to network
interventions, \citet{ErolPariseTeytelboym2023}
study how to select initial adopters in diffusion
models, and \citet{DasarathaVenkateshVohra2026}
study which firms to bail out in financial networks.

\Para{Outline of the Paper}
Sections~\ref{sec:model} and~\ref{secequilibrium} present the model and characterize equilibrium forecasts.
Section~\ref{secwelfare} studies optimal public disclosure, and Section~\ref{secoptimal} introduces targeting.
Section~\ref{sec:conclusion} concludes.
The \hyperref[app:proofs]{Appendix} contains the proofs.
The Online Appendix provides extensions including anti-coordination motives, endogenous acquisition of private information, and the computation of optimal receiver shares for finitely many types.

\section{Model}\label{sec:model}
Consider a beauty contest game with a unit mass of agents uniformly distributed on $[0,1]$.
Each agent $i$ chooses an action $a_i\in\mathbb{R}$, which I interpret as his forecast of a common economic fundamental $\theta\in\mathbb{R}$.
An action profile is a square-integrable function $a:[0,1]\to\mathbb{R}$ with $a(i)=a_i$.
Agents care about forecast accuracy and may also wish to match the forecasts of others.
I represent these coordination motives by a directed, weighted graphon $W:[0,1]^2\to\mathbb{R}_+$, which I assume to be bounded and Borel measurable \citep{PariseOzdaglar2023}.
Here, $W(i,j)$ denotes $i$'s coordination motive with $j$.
For any measurable set $S\subseteq[0,1]$, agent $i$'s payoff assigns a total weight of $\int_S W(i,j)\,dj$ to matching the forecasts of agents in $S$.
I refer to $i$'s weighted out-degree, $d_i\equiv\int_0^1 W(i,j)\,dj$, as his \textit{total coordination motive}.

\paragraph{Payoff structure.}
Given an action profile $a$ and a graphon $W$, let
\[
    L_i(a,W)\equiv\int_0^1 W(i,j)(a_i-a_j)^2\,dj,
    \qquad \bar L(a,W)\equiv\int_0^1 L_k(a,W)\,dk
\]
denote $i$'s coordination loss and the population average coordination loss, respectively.
Following \citet{MorrisShin2002}, I specify agent $i$'s payoff as
\begin{equation}\label{eq:payoff}
    u_i(a,\theta,W)
        =-(a_i-\theta)^2+\bigl(\bar L(a,W)-L_i(a,W)\bigr).
\end{equation}
The first term in \eqref{eq:payoff} penalizes forecast errors.
The second term captures the beauty contest by rewarding agents with below-average coordination losses and penalizing those with above-average losses.
Since agent $i$ has measure zero, he takes $\bar L(a,W)$ as given and has an incentive to coordinate whenever $d_i>0$.

The beauty contest term is zero-sum because the rewards exactly offset the penalties for every action profile.
Aggregate welfare depends only on forecast accuracy and is given by
\[
    v(a,\theta)\equiv\int_0^1 u_i(a,\theta,W)\,di
        =-\int_0^1(a_i-\theta)^2\,di.
\]
The model of \citet{MorrisShin2002} is a special case of this framework.
Normalizing the coefficient on the squared forecast error to one yields the constant graphon $W(i,j)=r/(1-r)$, where $r\in(0,1)$ is their coordination parameter.

\paragraph{Information structure.}
Each agent $i$ observes a private signal $x_i$ and a public signal $y$ about $\theta$, given by
\[
    x_i=\theta+\varepsilon_i,
    \qquad y=\theta+\varepsilon_y.
\]
Only agent $i$ observes $x_i$, and the realization of $y$ is common knowledge.
Agents share an improper uniform prior on $\theta$.
Conditional on any $\theta\in\mathbb{R}$, the signal errors are mutually independent and satisfy
\[
    \varepsilon_i\sim\mathcal{N}(0,\tau_x^{-1}),
    \qquad \varepsilon_y\sim\mathcal{N}(0,\tau_y^{-1}).
\]
I refer to the pair of private and public signal precisions $(\tau_x,\tau_y)\in(0,\infty)^2$ as the information structure.
The graphon $W$ and the information structure are common knowledge.

Let $\mathbf{s}_i\equiv(x_i,y)$ denote agent $i$'s signal vector.
His posterior distribution of $\theta$ is
\[
    \theta\mid\mathbf{s}_i \sim\mathcal{N}\!\left(
        (1-\gamma)y+\gamma x_i,\, (\tau_x+\tau_y)^{-1}
    \right),
\]
where $\gamma\equiv\tau_x/(\tau_x+\tau_y)$ is the relative precision of private information.
I write $\mathbb{E}_i[\cdot]$ for expectation conditional on $\mathbf{s}_i$ and $\mathbb{E}_\theta[\cdot]$ for expectation over signal errors holding $\theta$ fixed.

\paragraph{Equilibrium.}
After observing their signals, agents simultaneously choose their actions.
A strategy profile $\sigma$ is a Borel measurable mapping $(i,x,y)\mapsto\sigma_i(x,y)$ from $[0,1]\times\mathbb{R}^2$ to $\mathbb{R}$.
I require that, for some $K<\infty$ and all $\theta,y\in\mathbb{R}$,
\[
    \int_0^1\mathbb{E}_\theta[\sigma_j(\mathbf{s}_j)^2]\,dj
        \leq K(1+\theta^2),
    \qquad \int_0^1\mathbb{E}[\sigma_j(\mathbf{s}_j)^2\mid y]\,dj<\infty.
\]
The first condition allows the population mean of expected squared forecasts to grow at most quadratically in $\theta$.
The second applies only when agents observe a common signal.
These conditions ensure finite expected welfare and interim payoffs and hold for all affine strategy profiles with bounded Borel coefficients.

I define interim payoffs by taking the conditional expectation of each pairwise loss before integrating over agents.%
\footnote{This formulation does not require the realized profile of private signals $j\mapsto x_j$ to be measurable.
    \citet{MiyashitaUi2024} address the aggregation of random actions in large population games using the Pettis integral.}
Since agent $i$ takes the expected average coordination loss as given, I omit it from his interim payoff.
Given his signals $\mathbf{s}_i$ and the other agents' strategies $\sigma_{-i}$, his payoff from action $\alpha$ is
\[
    U_i(\alpha\mid\mathbf{s}_i,\sigma_{-i}) \equiv -\mathbb{E}_i[(\alpha-\theta)^2]
        -\int_0^1 W(i,j)\mathbb{E}_i\!\left[(\alpha-\sigma_j(\mathbf{s}_j))^2\right]\,dj.
\]
A strategy profile $\sigma^*$ is a \textit{Bayesian Nash equilibrium} if, for every agent $i$ and every signal realization $\mathbf{s}_i$,
\[
    \sigma_i^*(\mathbf{s}_i) \in\arg\max_{\alpha\in\mathbb{R}} U_i(\alpha\mid\mathbf{s}_i,\sigma_{-i}^*).
\]
Since the prior is improper, I define expected welfare under $\sigma$ at each state~$\theta$ as
\[
    V_\theta(\sigma) \equiv -\int_0^1\mathbb{E}_\theta\!\left[
        \bigl(\sigma_i(\mathbf{s}_i)-\theta\bigr)^2
    \right]\,di.
\]

\section{Equilibrium Characterization}\label{secequilibrium}
If agent $i$ cared only about forecast accuracy, he would choose his posterior mean
\[
    m_i\equiv\mathbb{E}_i[\theta]=(1-\gamma)y+\gamma x_i,
\]
placing weight $1-\gamma$ on the public signal.
To coordinate with others, he weighs his posterior mean against the actions he expects them to take.
I express his best response using the \textit{normalized graphon} $W_d$ and its associated integral operator $T$, defined by
\begin{equation}\label{eq:W_definition}
    W_d(i,j)\equiv\frac{W(i,j)}{1+d_i},
    \qquad (Tf)_i\equiv\int_0^1 W_d(i,j)f_j\,dj.
\end{equation}
By strict concavity of each agent's interim payoff in his action, a strategy profile $\sigma$ is a Bayesian Nash equilibrium if and only if
\begin{equation}\label{BR0}
    \sigma_i(\mathbf{s}_i)-m_i
        =\int_0^1 W_d(i,j) \bigl(\mathbb{E}_i[\sigma_j(\mathbf{s}_j)]-m_i\bigr)\,dj
\end{equation}
for every $i$ and $\mathbf{s}_i$.
For each such pair, $\mathbb{E}_i[\sigma_j(\mathbf{s}_j)]$ is finite for almost every $j$ (Appendix~\ref{proof:equilibrium}).
I set the integrand to zero on the exceptional set.

I first look for an equilibrium of the form $\sigma_j(\mathbf{s}_j)=b_j y+(1-b_j)x_j$, with $b$ bounded and Borel measurable.
For $j\ne i$, conditional independence of signal errors implies $\mathbb{E}_i[x_j]=m_i$, so
\begin{equation}\label{BR00}
    \mathbb{E}_i[\sigma_j(\mathbf{s}_j)]-m_i
        =b_j(y-m_i)=\gamma b_j(y-x_i).
\end{equation}
Substituting \eqref{BR00} into \eqref{BR0} and matching coefficients gives
\begin{equation}\label{BR000}
    b_i-(1-\gamma)=\gamma(Tb)_i.
\end{equation}
The left-hand side measures agent $i$'s excess sensitivity to public information, the additional weight he places on $y$ to coordinate with others.
The right-hand side depends on how strongly those he wishes to match respond to $y$, which in turn depends on whom they wish to match.
I capture these first- and higher-order coordination motives using Katz--Bonacich out-centrality, which I refer to simply as centrality.

\begin{define}\label{centrality}
For $\delta\in[0,1]$, agent $i$'s \textit{Katz--Bonacich centrality} in the normalized graphon~$W_d$~is
\[
    c_i(\delta,W_d)
        \equiv\sum_{k=1}^{\infty}\delta^k C_i^{[k]},
    \qquad C_i^{[k]}\equiv(T^k\mathbf{1})_i,
\]
where $\mathbf{1}$ denotes the constant function equal to one.%
\footnote{\citet{AvellaMedinaPariseSchaubSegarra2020} define Katz--Bonacich centrality for symmetric graphons.
    I allow for directed links and omit the $k=0$ term.
    Since $W$ is bounded and nonnegative, $\rho\equiv\sup_i C_i^{[1]}<1$ and $0\leq C_i^{[k]}\leq\rho^k$.
    Hence, the series converges even at $\delta=1$.}
\end{define}
I call $C_i^{[k]}$ agent $i$'s \textit{$k$th-order coordination motive}.
His \textit{first-order coordination motive}, \mbox{$C_i^{[1]}=d_i/(1+d_i)$}, is the total normalized weight he assigns to his forecasts of others' actions in \eqref{BR0}.
Iterating \eqref{BR000} shows that $C_i^{[k]}$ enters with discount factor $\gamma^k$.
The uniqueness argument also allows for nonlinear strategies.

\begin{prop}\label{propequilibrium}
For any $\tau_x,\tau_y>0$, the game has a unique Bayesian Nash equilibrium.
The equilibrium strategy of each agent $i$ is
\begin{equation}\label{equilibrium}
    \sigma_i^*(\mathbf{s}_i)=b_i^* y+(1-b_i^*)x_i,
    \qquad b_i^*=(1-\gamma)\bigl(1+c_i(\gamma,W_d)\bigr).
\end{equation}
In particular, $1-\gamma\leq b_i^*<1$.
\end{prop}

An agent's reliance on public information depends both on how strongly he wishes to coordinate and on whom he wishes to match.
Consider two agents with the same positive total coordination motive.
The first wishes to match agents who care only about forecast accuracy and thus place weight $1-\gamma$ on $y$.
The second wishes to match agents who also coordinate with one another.
These agents place additional weight on $y$ because it helps them predict one another's actions.
Anticipating their stronger response to $y$, the second agent places more weight on it than the first.
The second agent is more central because he alone has higher-order coordination motives.

The discount factor $\gamma$ in \eqref{equilibrium} reflects how agents form higher-order expectations.
As \citet{MorrisShin2002} show, these expectations place progressively less weight on private information and converge to the public signal.%
\footnote{\citet{Woodford2001} studies the sluggish response of higher-order expectations to monetary shocks.}
For $j\ne i$, agent $i$ knows $y$ and uses $m_i$ to predict $x_j$, so
\[
    \mathbb{E}_i[m_j]
        =(1-\gamma)y+\gamma m_i.
\]
Agent $i$ thus expects $j$'s posterior mean to lie between his own and $y$.
Each additional expectation multiplies the distance to $y$ by $\gamma$.
To trace this effect through a sequence of agents $i_0=i,i_1,\ldots,i_k$ with adjacent agents distinct, let
\[
    H_i^{[k]}\equiv \mathbb{E}_{i_0}\cdots\mathbb{E}_{i_k}[\theta],
    \qquad H_i^{[0]}=m_i.
\]
Iterating $H_i^{[k]}-y=\gamma(H_i^{[k-1]}-y)$ gives $H_i^{[k]}=y+\gamma^{k+1}(x_i-y)$.
Hence, for $k\geq1$,
\begin{equation}\label{BR3}
    H_i^{[k]}-H_i^{[k-1]}
        =(1-\gamma)\gamma^k(y-x_i).
\end{equation}
Combining \eqref{equilibrium} and \eqref{BR3} gives
\begin{equation}\label{BR2}
    \sigma_i^*(\mathbf{s}_i)-m_i
        =\sum_{k=1}^{\infty}C_i^{[k]} \bigl(H_i^{[k]}-H_i^{[k-1]}\bigr).
\end{equation}

Equation~\eqref{BR2} separates the roles of the graphon and the information structure.
The successive changes in expectations sum to $y-m_i$.
The information structure determines how this gap is divided across orders, with a fraction $(1-\gamma)\gamma^{k-1}$ at order $k$.
The graphon determines how much of each change enters agent $i$'s equilibrium forecast through his $k$th-order coordination motive $C_i^{[k]}$.
Two agents with identical signal realizations can thus have the same hierarchy of expectations and still respond differently to $y$ because they wish to match different agents.

When all agents have the same total coordination motive, whom they wish to match no longer matters for their equilibrium behavior.
I call a graphon $W$ \textit{$D$-regular} if $d_i=D$ for every $i$.
Under regularity, $C_i^{[k]}=[D/(1+D)]^k$ for every $i$ and $k\geq1$, so all agents place the same equilibrium weight on $y$,
\[
    b_i^*=\frac{1-\gamma}{1-\gamma D/(1+D)}.
\]
Every $D$-regular graphon is \textit{strategically equivalent} to the constant graphon $W\equiv D$ in that both induce the same equilibrium for every pair of signal precisions in the model of Section~\ref{sec:model}.

Finally, for a given graphon, an increase in private precision reduces the weight $1-\gamma$ on $y$ in the posterior mean.
It also raises $\gamma$, giving greater relative weight to higher-order coordination motives in equilibrium.
The first effect dominates, so $b_i^*$ strictly decreases with private precision $\tau_x$ and strictly increases with public precision $\tau_y$, holding the other precision fixed.

\section{Optimal Precision of Public Information}\label{secwelfare}
Fix a graphon $W$ and signal precisions $\tau_x,\tau_y>0$.
The policymaker chooses the precision of public information
subject to an upper bound $\tau_y$.
For example, a central bank's forecasting capacity
may limit the precision of the forecast it can release.

Before any signals are realized, the policymaker chooses
a precision $\tau\in[0,\tau_y]$ at no cost and publicly
commits to the corresponding Gaussian disclosure rule.
At $\tau=0$, she withholds $y$ (\textit{no disclosure}).
For $\tau>0$, she releases a signal $z$ to all agents,
and its realization is common knowledge.
At \textit{full precision} ($\tau=\tau_y$), $z=y$.
For $0<\tau<\tau_y$, she adds Gaussian noise to $y$,
\[
    z=y+\eta,
    \qquad
    \eta\sim\mathcal{N}\!\left(0,\tau^{-1}-\tau_y^{-1}\right),
\]
where $\eta$ is independent of all signal errors
at every state.

For $\tau>0$, Proposition~\ref{propequilibrium} applies
with $z$ and $\tau$ in place of $y$ and $\tau_y$,
respectively.
Under no disclosure, $x_i$ is agent $i$'s best forecast
of both $\theta$ and every other agent's private signal.
In the unique equilibrium, each agent chooses $a_i=x_i$
(Appendix~\ref{proof:equilibrium}).
In either case, forecast errors depend only on signal
errors, so equilibrium welfare is the same in every state.
I denote it by $V(\tau_x,\tau\mid W)$.

Agents with positive coordination motives place
more weight on $z$ than forecast accuracy alone
would warrant.
The policymaker can reduce their reliance on the public
signal by adding noise, but doing so also makes
the signal less informative about $\theta$.

\begin{prop}\label{proppub}
For any graphon $W$ and any $\tau_x,\tau_y>0$,
\[
    \underset{0\leq\tau\leq\tau_y}{\arg\max}\,
    V(\tau_x,\tau\mid W)
    \subseteq \{0,\tau_y\}.
\]
\end{prop}

Proposition~\ref{proppub} extends the \textit{bang-bang}
result of \citet{MorrisShin2002} to every graphon.
Even a noisy announcement helps agents predict
one another's actions because they all observe
the same realization.
If $d_i>0$ on a set of positive mass, the loss
from excess sensitivity rises relative to the
information gain as precision falls.
Thus, whenever adding noise improves on full precision,
the policymaker can do even better by withholding $y$
altogether.

The policymaker therefore need only compare public
disclosure at full precision with no disclosure.
Taking the latter as the benchmark, I write
the change in welfare as
\[
    \Delta V(\tau_x,\tau_y\mid W)
    \equiv V(\tau_x,\tau_y\mid W)-V(\tau_x,0\mid W).
\]
Under no disclosure, each agent relies exclusively
on his private signal, so $V(\tau_x,0\mid W)=-1/\tau_x$
for every graphon.
Thus, $W$ affects $\Delta V$ only through the weights
agents place on $y$ at full precision.

\subsection{Mean Squared Centrality}
By Proposition~\ref{propequilibrium}, agent $i$'s
excess sensitivity to $y$ is $(1-\gamma)c_i(\gamma,W_d)$.
Since the loss in forecast accuracy is quadratic
in this excess weight, an agent with twice the
centrality incurs four times the loss.
The aggregate loss is therefore proportional to
the mean of agents' squared centralities.

\begin{define}\label{mscentrality}
For any discount factor $\delta\in[0,1]$, the
\textit{mean squared centrality} of the normalized
graphon $W_d$ is
\[
    \mathrm{MSC}(\delta,W_d)
    \equiv\int_0^1 c_i(\delta,W_d)^2\,di.
\]
\end{define}

\begin{prop}\label{prop:welfare}
For any graphon $W$ and $\tau_x,\tau_y>0$,
\begin{equation}\label{eq:delta_v}
    \Delta V(\tau_x,\tau_y\mid W)
    =\frac{1-\gamma}{\tau_x}
    \bigl[1-\mathrm{MSC}(\gamma,W_d)\bigr].
\end{equation}
Full precision is optimal if and only if
$\mathrm{MSC}(\gamma,W_d)\leq1$.
\end{prop}

The first factor in \eqref{eq:delta_v} is the
\textit{information gain}, the reduction in mean
squared forecast error from using $m_i$ in place
of $x_i$.
To see how much of this gain is lost to coordination,
write $c_i=c_i(\gamma,W_d)$ and rearrange
\eqref{equilibrium} as
\[
    \sigma_i^*(\mathbf{s}_i)-m_i
    =c_i(m_i-x_i).
\]
If agent $i$ cared only about forecast accuracy,
disclosure would move his forecast from $x_i$ to $m_i$.
His desire to coordinate induces him to overshoot
$m_i$ by $c_i$ times that distance.
At $c_i=1$, his posterior mean lies exactly halfway
between his equilibrium forecasts with and without
disclosure, making the two equally accurate in
expectation.

Since forecast losses are quadratic, agent $i$'s
loss from excess sensitivity is $c_i^2$ times
the information gain.
Disclosure therefore improves his forecast accuracy
if and only if $c_i<1$.
As the information gain is the same for everyone,
mean squared centrality is the ratio of the aggregate
loss from excess sensitivity to the aggregate
information gain.

\begin{example}\label{examplelf}
Consider two groups of equal size, \textit{leaders}
and \textit{followers}, with first-order coordination
motives $w_L$ and $w_F$, respectively.
Every agent distributes his coordination weight
uniformly across the leaders.
Under public disclosure at full precision,
Definition~\ref{centrality} gives the centrality
of each agent in group $h\in\{L,F\}$ as
\[
    c_h=\gamma w_h(1+c_L)
    =\frac{\gamma w_h}{1-\gamma w_L}.
\]
In Figure~\ref{figurecore}, I hold each agent's
total coordination motive $d_i$ and both signal
precisions fixed and vary only which group leads.

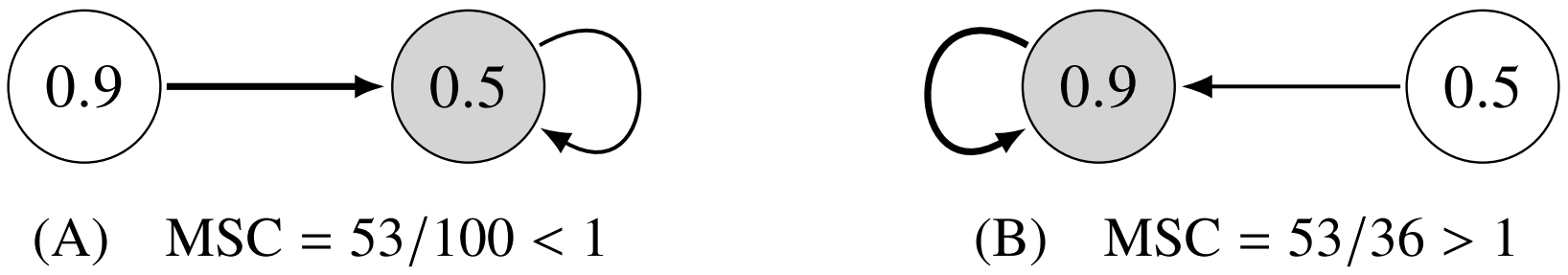
\begin{figure}[htbp]
    \centering
    \begin{tikzpicture}[
        group/.style={draw,circle,font=\normalsize,minimum size=10.5mm,inner sep=0pt,line width=0.45pt},
        leader/.style={group,fill=black!17},
        link/.style={-{Latex[length=2.15mm,width=1.65mm]},line width=0.75pt,shorten >=1pt,shorten <=1pt},
        strong/.style={link,line width=1.35pt},
        panel/.style={font=\small,inner sep=0pt}]
        \node[group] (a1) at (0,0) {$0.9$};
        \node[leader] (a2) at (2.65,0) {$0.5$};
        \draw[strong] (a1) -- (a2);
        \draw[link] (a2) to[out=30,in=-30,looseness=5.1] (a2);
        \node[panel] at (1.63,-1.07) {(A)\quad $\mathrm{MSC}=53/100<1$};
        \begin{scope}[xshift=7cm]
            \node[leader] (b1) at (0,0) {$0.9$};
            \node[group] (b2) at (2.65,0) {$0.5$};
            \draw[link] (b2) -- (b1);
            \draw[strong] (b1) to[out=150,in=210,looseness=5.1] (b1);
            \node[panel] at (1.02,-1.07) {(B)\quad $\mathrm{MSC}=53/36>1$};
        \end{scope}
    \end{tikzpicture}
    \caption{Public disclosure raises welfare in (A) and lowers it in (B).
    Arrows point to leaders (shaded).
    Numbers and arrow widths show first-order coordination motives.
    Both panels use $\tau_x=1$ and $\tau_y=0.5$.}
    \label{figurecore}
\end{figure}

In Panel~(A), the agents with the weaker coordination
motive lead. Public disclosure improves everyone's
forecast since $c_L=1/2$ and $c_F=9/10$.

In Panel~(B), the agents with the stronger coordination
motive lead. Each now puts more weight on $y$ because
he expects the others in his group to do the same.
Their centrality rises from $9/10$ to $3/2$.
These agents alone account for a loss of
$(1/2)(3/2)^2=9/8$ in units of the information gain.
This exceeds the information gain of the entire
population.
\end{example}

\subsection{Average Coordination Motive}
Suppose the policymaker knows how strongly agents wish
to coordinate on average but does not know whom
they wish to match.
For given signal precisions, she can be sure that
public disclosure of $y$ raises welfare if this
average is sufficiently low.

\begin{define}\label{def:acm}
The \textit{average coordination motive} of a graphon
$W$ is
\begin{equation}\label{eq:acm}
    \bar d\equiv\int_0^1 d_i\,di
    =\int_0^1\int_0^1 W(i,j)\,dj\,di.
\end{equation}
\end{define}

Even if the agents whom $i$ wishes to match rely
almost entirely on $y$, his first-order coordination
motive limits how much extra weight he places on it.
Since $b_j^*<1$ for every $j$, \eqref{BR000} and
\eqref{equilibrium} imply
\[
    c_i(\gamma,W_d)
    \leq\frac{\gamma}{1-\gamma}\frac{d_i}{1+d_i},
\]
with strict inequality whenever $d_i>0$.

Squaring and averaging across agents gives an upper
bound on mean squared centrality in terms of the
average of squared first-order coordination motives.
Let $H(\bar d)$ denote the largest possible value
of this average given $\bar d$.
If $\bar d=0$, centrality is zero almost everywhere.
For $\bar d>0$, the sharp upper bound is
\begin{equation}\label{eq:msc-upper}
    \mathrm{MSC}(\gamma,W_d)
    <\left(\frac{\gamma}{1-\gamma}\right)^2 H(\bar d),
    \qquad
    H(\bar d)\equiv
    \begin{cases}
        \bar d/4, & 0\leq\bar d\leq1,\\[2pt]
        \bigl(\bar d/(1+\bar d)\bigr)^2, & \bar d>1.
    \end{cases}
\end{equation}
By Proposition~\ref{prop:welfare}, public disclosure
of $y$ raises welfare whenever this bound is at most one.
Since $\gamma/(1-\gamma)=\tau_x/\tau_y$ and the bound
is sharp, it determines exactly how precise $y$ must
be relative to private information for the policymaker
to recommend disclosure on the basis of $\bar d$ alone.

\begin{cor}\label{prop:sharp-acm}
Fix $\bar d>0$ and $\tau_x,\tau_y>0$.
Full precision is uniquely optimal for every graphon
with average coordination motive $\bar d$ if and only if
\[
    \frac{\tau_y}{\tau_x}\geq\sqrt{H(\bar d)}.
\]
Below this threshold, full precision is uniquely
optimal for some graphons with the same average
coordination motive and no disclosure for others.
\end{cor}

In the symmetric model of \citet{MorrisShin2002}, public
disclosure raises welfare relative to no disclosure
when public and private signals are equally precise
\citep{Svensson2006}.
This guarantee extends to every graphon.
Without information about the graphon, no lower
precision ratio suffices, since $\sqrt{H(\bar d)}$
approaches one as $\bar d$ grows.%
\footnote{At $\tau_y/\tau_x=\sqrt{H(\bar d)}$,
the welfare gain can be arbitrarily small across
graphons with the same $\bar d$.
Above this threshold, it is bounded away from zero
for given signal precisions.}
If the policymaker knows that $\bar d=1$, however,
a public signal half as precise as a private
signal suffices.

In their symmetric model, $\bar d\leq1$ also guarantees a welfare gain from public
disclosure regardless of signal precisions.
With heterogeneous coordination motives, no positive
$\bar d$ provides such a guarantee.
Even an arbitrarily low average can conceal a small
group of agents with strong incentives to match
one another.
When $y$ is sufficiently noisy, their losses from
excess sensitivity alone can outweigh the information
gain of the entire population.

Conversely, for any fixed $\tau_y/\tau_x<1$,
no disclosure is uniquely optimal in the symmetric
model of \citet{MorrisShin2002} once $\bar d$ is
sufficiently large.
Suppose instead that all coordination is directed
toward agents who care only about forecast accuracy.
Since these agents choose their posterior means,
all higher-order coordination motives vanish.
Every agent's centrality is then below one, so
full precision is uniquely optimal however large
$\bar d$ is.

\subsection{Cohesiveness}
The policymaker can sometimes rule out full precision
knowing only the size of a single group and how
strongly its members wish to match one another.
To capture the latter, I adapt the notion of
cohesiveness from \citet{Morris2000}.

\begin{define}\label{def:cohesive}
For $\ell\in(0,1]$ and $\varepsilon\in[0,1)$, I call a graphon $W$ \textit{$(\ell,\varepsilon)$-cohesive} if there exists a measurable set $S\subseteq[0,1]$ of mass at least $\ell$ such that
\[
    \int_S W_d(i,j)\,dj\geq\varepsilon
    \qquad\text{for almost every }i\in S.
\]
\end{define}

In the best-response equation~\eqref{BR0}, almost
every member of $S$ places a total normalized weight
of at least $\varepsilon$ on his forecasts of other
members' actions.
Since the same lower bound applies almost everywhere on $S$,
coordination within the group alone makes almost
every member at least as central as a leader in
Example~\ref{examplelf} with $w_L=\varepsilon$.
As $S$ has mass at least $\ell$, this gives
the sharp lower bound
\begin{equation}\label{eq:msc-lower}
    \mathrm{MSC}(\gamma,W_d)
        \geq\ell\left(\frac{\gamma\varepsilon}
        {1-\gamma\varepsilon}\right)^2.
\end{equation}

\begin{cor}\label{prop:cohesive}
Fix $\ell\in(0,1]$, $\varepsilon\in[0,1)$, and $\tau_x,\tau_y>0$.
No disclosure is uniquely optimal for every $(\ell,\varepsilon)$-cohesive graphon if and only if
\[
    \frac{\tau_y}{\tau_x}<\varepsilon(1+\sqrt{\ell})-1.
\]
\end{cor}

The smaller the group, the greater the loss from
excess sensitivity per member required to outweigh
the information gain of the entire population.
Accordingly, the smaller the group, the stronger
its members' incentives to coordinate with one
another must be to rule out full precision.%
\footnote{At equality in Corollary~\ref{prop:cohesive},
no disclosure is optimal for every graphon in the
class and ties with full precision for those attaining
the lower bound in \eqref{eq:msc-lower}.}
The policymaker need only know that such a group exists.
She need not identify its members or know how
outsiders interact.

In Figure~\ref{figurecore}, even knowing every
agent's total coordination motive is insufficient
to determine the optimal policy.
In Panel~(B), however, information about the leaders
alone suffices.
The leaders make the graphon $(0.5,0.9)$-cohesive,
so \eqref{eq:msc-lower} gives
$\mathrm{MSC}(\gamma,W_d)\geq9/8$.
No disclosure is therefore uniquely optimal regardless
of whom the followers wish to match.

\subsection{The Social Value of Private Information}
\label{rem:private-information}

Fix $\tau_y>0$ and suppose the policymaker releases
$y$ to everyone at full precision.
At $\tau_x=0$, agents observe only $y$.
For any graphon, an increase in private precision
from $\tau_x\geq0$ to $\tau_x'>\tau_x$ strictly
improves every agent's forecast accuracy.
To see why, consider the two effects of an increase
in private precision.
Each agent receives a more informative private signal
and places more weight on it.
Since his desire to coordinate leads him to
underweight private information, the additional
weight never takes him beyond the weight that
minimizes his mean squared forecast error.
Both effects therefore favor forecast accuracy.

The average coordination motive determines how much
of the welfare gain from better private information
is guaranteed regardless of whom agents wish to match.
Taking the infimum over all graphons with average
coordination motive $\bar d\geq0$ gives
\begin{equation}\label{eq:private-gain}
    \inf_W \bigl[V(\tau_x',\tau_y\mid W)
    -V(\tau_x,\tau_y\mid W)\bigr]
    =\left(\frac{1}{\tau_x+\tau_y}
    -\frac{1}{\tau_x'+\tau_y}\right)
    \bigl[1-H(\bar d)\bigr].
\end{equation}
The term in parentheses is the welfare gain
in the absence of coordination.
Thus, the fraction of this gain guaranteed by
$\bar d$ alone is independent of both signal
precisions and the size of the improvement.
For $\bar d\leq1$, this fraction is at least
three quarters.

\section{Optimal Targeting}\label{secoptimal}
In the previous section, any signal the policymaker releases must be available to everyone.
The cost of this restriction is illustrated by
Panel~(B) of Figure~\ref{figurecore}.
The leaders' excess sensitivity to $y$ makes it
optimal to withhold the signal from everyone.
The followers consequently forgo useful information
about $\theta$, even though sharing $y$ with them
alone would leave the leaders' forecasts unchanged.
I now allow the policymaker to choose both the precision
of her announcement and who receives it.

Fix a graphon $W$ and signal precisions
$\tau_x,\tau_y>0$, and let $N=[0,1]$ denote
the population.
Before any signals are realized, the policymaker publicly
commits to an \textit{information policy} $(\tau,R)$,
where $\tau\in[0,\tau_y]$ is the precision of the
signal and $R\subseteq N$ is the measurable set
of agents who receive it.%
\footnote{I identify receiver sets that differ only
on a null set and use Borel representatives throughout.}
At $\tau=0$, the policymaker withholds $y$.
Otherwise, she generates $z$ according to the
Gaussian disclosure rule of Section~\ref{secwelfare}
and sends the same realization to all agents in $R$
and no one else.%
\footnote{\citet{MiyashitaUi2025} study the design
of agent-specific signals in network games.
Here agents retain their private signals, and
even at full precision the policymaker reveals only
her noisy signal $y$ to all receivers.}
Thus, disclosure is public if and only if
$\tau>0$ and $R=N$.

\subsection{Optimal Precision with Targeting}\label{sec:planner}
To see how targeting affects the policymaker's choice
of precision, consider a policy $(\tau,R)$ with
$\tau>0$.
Let $\gamma_\tau\equiv\tau_x/(\tau_x+\tau)$ denote
the relative precision of private information.
Regardless of who else observes $z$, receiver $i$'s
best forecast of $\theta$ is his posterior mean
$m_i=(1-\gamma_\tau)z+\gamma_\tau x_i$.
His incentive to place extra weight on $z$, however,
depends on which of the agents he wishes to match
also observe it.

In equilibrium, a nonreceiver $j$ follows his private
signal $x_j$, since it is his best forecast of
$\theta$, $z$, and every other agent's private signal.
Receiver $i$'s best forecast of $j$'s action is
$\mathbb{E}_i[x_j]=m_i$.
Only the desire to match other receivers induces
$i$ to place extra weight on $z$.

I restrict the normalized graphon to
links between receivers.
With $\mathbf{1}_R$ denoting the indicator of $R$,
the resulting graphon and centralities are
\[
    W_d^R(i,j)\equiv
    \mathbf{1}_R(i)W_d(i,j)\mathbf{1}_R(j),
    \qquad
    c_i^R\equiv c_i(\gamma_\tau,W_d^R).
\]
The denominator $1+d_i$ still includes $i$'s
coordination motives with nonreceivers.
In the unique equilibrium, receiver $i$'s weight
on $z$ and his forecast are%
\footnote{Section~\ref{sec:model} applies with
$\mathbf{s}_i=(x_i,z)$ for receivers and
$\mathbf{s}_i=x_i$ otherwise.
Appendix~\ref{proof:partial} proves uniqueness
without imposing linearity.}
\begin{equation}\label{semieqm}
    b_i^R=(1-\gamma_\tau)(1+c_i^R),
    \qquad
    \sigma_i^R(\mathbf{s}_i)=m_i+c_i^R(m_i-x_i).
\end{equation}

Only receivers' forecasts change under disclosure.
Each receiver gains $(1-\gamma_\tau)/\tau_x$ from
the additional information and loses $(c_i^R)^2$
times this gain through excess sensitivity.
The policymaker chooses $(\tau,R)$ to maximize
equilibrium welfare $V(\tau,R)$, where
\begin{equation}\label{eqntarget}
    V(\tau,R)-V(0,\varnothing)
    =\frac{1-\gamma_\tau}{\tau_x}
    \bigl[|R|-\mathrm{MSC}(\gamma_\tau,W_d^R)\bigr].
\end{equation}

For a fixed receiver set $R$ with $|R|>0$, the
logic of Proposition~\ref{proppub} still applies.
Higher precision increases the information gain
and weakly reduces each receiver's centrality.
Thus, whenever a noisy release improves on no
disclosure, sending $y$ unchanged to the same
receivers raises welfare further.
Allowing the policymaker to choose the receivers
also rules out no disclosure.

\begin{prop}\label{prop:optimal-precision}
For any graphon, every optimal policy uses full precision ($\tau=\tau_y$).
\end{prop}

The policymaker can always improve on no disclosure
by sharing $y$ with a sufficiently small group.
Each receiver learns as much about $\theta$ as
under public disclosure.
He has little incentive to put extra weight
on $y$ to predict other receivers' actions.
Since $W_d$ is bounded, the total normalized weight
he assigns to matching them tends to zero as the
group shrinks.
His loss from excess sensitivity vanishes,
leaving him nearly the entire information gain.

\subsection{When Public Disclosure Is Optimal}
\label{sec:full-targeting}
By Proposition~\ref{prop:optimal-precision}, the
policymaker's only remaining decision is who
receives $y$.
I henceforth set $\tau=\tau_y$, so $\gamma_\tau=\gamma$.
To determine whether the policymaker should inform
everyone, I examine how withholding $y$ from a
group of agents affects welfare.

Consider any receiver set $R$.
If the policymaker withholds $y$ from a group
$S\subseteq R$, only members of $S$ forgo the
information gain.
Those who retain access learn just as much
about $\theta$ as before.
Since members of $S$ now rely solely on their
private signals, the remaining receivers may
have less incentive to put extra weight on $y$
to predict others' actions.
Thus, withholding $y$ from $S$ may reduce losses
from excess sensitivity even among those who
retain access.

By \eqref{eqntarget}, the reduction in aggregate
losses, in units of the information gain, is
\[
    M(R)-M(R\setminus S),
    \qquad\text{where}\qquad
    M(R)\equiv\mathrm{MSC}(\gamma,W_d^R)
    =\int_R(c_i^R)^2\,di.
\]
Since each agent has measure zero, I compare
informing all members of a small group $S$ with
informing none of them, holding access fixed
outside $S$.

\begin{define}\label{def:marginal-isc}\label{def:isc}
Given a measurable receiver set $R\subseteq N$,
agents' \textit{marginal contributions to MSC}
are given by the bounded measurable function
$i\mapsto\psi_i^R$ on $N$, defined up to a null set by
\[
    M(R\cup S)-M(R\setminus S)
    =\int_S\psi_i^R\,di+o(|S|),
\]
uniformly over measurable $S\subseteq N$ as $|S|\to0$.
\end{define}

In units of the information gain, $\psi_i^R$ measures
the marginal loss from informing agent $i$.
Consider a small group $S$.
If its members are receivers, the average of
$\psi_i^R$ over $S$ approximates the saving per
unit mass from withholding $y$ from them.
If they are nonreceivers, it approximates the
additional loss per unit mass from giving them access.
For a receiver $i\in R$, $(c_i^R)^2$ is his own
loss from excess sensitivity.
When $i$ receives $y$, other receivers may put
more weight on $y$ to predict his action.
Their additional losses account for the remainder
of $\psi_i^R$.
Thus,
\[
    \underbrace{1-\psi_i^R}_{\text{Marginal welfare gain}}
    =
    \underbrace{1-(c_i^R)^2}_{\text{Own gain}}
    -
    \underbrace{\bigl[\psi_i^R-(c_i^R)^2\bigr]}_{\text{Loss imposed on others}}.
\]

Under public disclosure ($R=N$), $\psi_i^N$ measures
the marginal saving from excluding agent $i$.
Once some members of $S$ lose access, other
receivers may rely less on $y$ to predict their
actions, leaving less to save by excluding the rest.
The cost in forgone information is $|S|$.
By \eqref{eqntarget} and Lemma~\ref{prop:isc}
in Appendix~\ref{proof:isc}, for any measurable
$S\subseteq N$,
\begin{equation}\label{prop:targeting}
    \frac{\tau_x}{1-\gamma}
    \bigl[V(\tau_y,N\setminus S)-V(\tau_y,N)\bigr]
    =M(N)-M(N\setminus S)-|S|
    \leq\int_S(\psi_i^N-1)\,di.
\end{equation}
Excluding $S$ can raise welfare only if
$\psi_i^N>1$ for a positive mass of agents in $S$.
The policymaker can then raise welfare by excluding
a sufficiently small subset of these agents.

\begin{prop}\label{propoptimalreceiver}
Public disclosure is optimal if and only if
$\psi_i^N\leq1$ almost everywhere.
Every optimal receiver set $R^*$ contains
$\{i\in N:\psi_i^N<1\}$ up to a null set.
\end{prop}

In Section~\ref{secwelfare}, the threshold of one
applied to the average loss $\mathrm{MSC}(\gamma,W_d)$.
With targeting, it applies to each agent's
marginal loss $\psi_i^N$.
The marginal loss from informing $i$ is greatest
when everyone else receives $y$.
If $\psi_i^N\leq1$, his gain in forecast accuracy
at least covers the losses he imposes on others
regardless of who else receives $y$.
If this holds for almost every agent,
public disclosure is optimal.

If $\psi_i^N>1$, the marginal loss from informing
$i$ exceeds the information gain under public disclosure.
If this holds for a positive mass of agents,
public disclosure is suboptimal.
It does not follow, however, that the policymaker
should exclude all of them.
Excluding some may reduce the marginal loss from
informing the rest to one or below.

Relative to no disclosure, public disclosure
raises welfare in Panel~(A) of Figure~\ref{figurecore}
and lowers it in Panel~(B).
When targeting is allowed, however, public disclosure
is suboptimal in both panels.
Let $\psi_L^N$ and $\psi_F^N$ denote the marginal
losses from informing a leader and a follower,
respectively, under public disclosure.
Since $\psi_F^N<1<\psi_L^N$ in both cases,
Proposition~\ref{propoptimalreceiver} implies that
every optimal policy informs almost every follower
and excludes a positive mass of leaders.

\subsection{Targeting Across Types}\label{sec:recipients}
Proposition~\ref{propoptimalreceiver} leaves open
which agents with $\psi_i^N\geq1$ should receive $y$.
A more complete characterization is possible
for block graphons.
Suppose the population $N$ is partitioned into
finitely many measurable types $N_1,\ldots,N_n$
of positive mass.
Each agent's coordination motive with another
agent depends only on their respective types.
The resulting \textit{block graphon} $W$ is
constant on each $N_g\times N_h$.

Since agents of the same type are interchangeable,
the policymaker need only choose what fraction
of each type to inform.
Let $R_g\equiv R\cap N_g$ be the set of type-$g$
receivers and $r_g\equiv |R_g|/|N_g|$ the receiver
share within type $g$.
Given the vector of receiver shares
$\mathbf{r}=(r_1,\ldots,r_n)$, let $c_g(\mathbf{r})$
denote the centrality of a type-$g$ receiver.
It is defined by continuity at $r_g=0$.
By \eqref{eqntarget}, the welfare gain over no
disclosure, in units of the information gain, is
\[
    G(\mathbf{r})\equiv
    \sum_{g=1}^n |R_g|
    \bigl[1-c_g(\mathbf{r})^2\bigr].
\]
Since each $N_g$ is atomless, every
$\mathbf{r}\in[0,1]^n$ is feasible.
An optimal policy exists because $G$ is smooth
on this compact set
(Appendix~\ref{proof:types}).

For any measurable $S\subseteq N_g$, moving from
$R\setminus S$ to $R\cup S$ raises $r_g$ by
$|S|/|N_g|$ and leaves all other shares unchanged.
This holds even when $S$ contains both receivers
and nonreceivers.
Since $M(R)=|R|-G(\mathbf{r})$, applying
Definition~\ref{def:marginal-isc} to this change
gives, for almost every $i\in N_g$,
\[
    \psi_i^R
    =\frac{1}{|N_g|}\frac{\partial}{\partial r_g}
    \left[\sum_h |N_h|r_h-G(\mathbf{r})\right]
    =1-\frac{1}{|N_g|}
    \frac{\partial G(\mathbf{r})}{\partial r_g}.
\]
The derivative is from the right at $r_g=0$
and from the left at $r_g=1$.
Thus receivers and nonreceivers of type $g$
have the same marginal contribution to MSC.
I denote this common value by $\psi_g(\mathbf{r})$.
Under public disclosure, $\psi_g^N\equiv\psi_g(\mathbf{1})=\psi_i^N$
for almost every $i\in N_g$.

Let $W_{gh}$ denote $W$ on $N_g\times N_h$ and
$d_g$ type $g$'s total coordination motive.
The normalized weight matrix $B$ and its symmetric
part $\mathbf{S}$ are
\[
    B_{gh}=\frac{W_{gh}}{1+d_g},\qquad
    d_g=\sum_h |N_h| W_{gh},\qquad
    \mathbf{S}=\frac{B+B^\top}{2}.
\]
The next proposition shows when $\mathbf{S}$
makes the first-order conditions sufficient,
guarantees uniqueness, or rules out an interior
optimum.

\begin{prop}
Every optimal policy $\mathbf{r}^*$ satisfies\label{prop:optimal-types}
\begin{equation}\label{eq:type-margins}
    \psi_g(\mathbf{r}^*)
    \begin{cases}
        \leq 1 & \text{if } r_g^*=1,\\
        = 1    & \text{if } 0<r_g^*<1,\\
        \geq 1 & \text{if } r_g^*=0,
    \end{cases}
    \qquad\text{for each type } g.
\end{equation}
These conditions are also sufficient when
$\mathbf{S}$ is positive semidefinite and
uniquely determine the optimal shares when
$\mathbf{S}$ is positive definite.
If $\mathbf{S}$ has a negative eigenvalue,
every optimal policy satisfies
$r_g^*\in\{0,1\}$ for at least one type $g$.
\end{prop}

The marginal welfare gain from informing agents
of type $g$ is $1-\psi_g(\mathbf{r})$ per unit mass.
At an optimum, the policymaker cannot raise
welfare at the margin by changing any one
receiver share.
A policy satisfying \eqref{eq:type-margins} may
still be improved by changing several shares
together.
Suppose she shifts access from type $g$ to type $h$.
Receivers of type $h$ may then find $y$ less
useful for predicting type-$g$ forecasts and
more useful for predicting one another's.
If $\mathbf{S}$ is positive semidefinite,
coordination within types is strong enough that
any scope for improving welfare must already be
apparent at the margin for at least one type.

\begin{example}\label{examplelfpolicy}
In both panels of Figure~\ref{figurecore},
Proposition~\ref{propoptimalreceiver} implies
$r_F^*=1$ and $r_L^*<1$.
Since $\psi_L(0,1)=0$, Proposition~\ref{prop:optimal-types}
also rules out $r_L^*=0$.
Solving $\psi_L(r_L^*,1)=1$ gives
\[
    r_L^*=\frac{1}{3\gamma w_L+2(\gamma w_F)^2}.
\]
Table~\ref{tab:lf-policy} reports the optimal leader share
and the reduction in mean squared forecast error
relative to no disclosure.
Public disclosure raises welfare in one network and lowers it in the other. With targeting, the policymaker informs all followers and about half the leaders in both networks. 
Mean squared forecast error falls by 22.7\% in Panel (A) and 22.5\% in Panel (B).

\begin{table}[!htbp]
    \centering
    \caption{Optimal targeting and forecast accuracy in the two networks of Figure~\ref{figurecore}.}
    \label{tab:lf-policy}
    \setlength{\arraycolsep}{0.9em}
    \renewcommand{\arraystretch}{1.2}
    \(\begin{array}{@{}lccc@{}}
        &&\multicolumn{2}{c}{\text{Reduction in mean squared forecast error}}\\
        \cline{3-4}
        \text{Figure~\ref{figurecore}}
            & r_L^*
            & \text{Public disclosure}
            & \text{Optimal targeting}\\
        \hline
        \text{Panel (A)}
            & 58.1\%
            & 15.7\%
            & 22.7\%\\
        \text{Panel (B)}
            & 49.5\%
            & -15.7\%
            & 22.5\%
    \end{array}\)
\end{table}

Figure~\ref{figurelfoptimal} keeps the network in
Figure~\ref{figurecore}(A) fixed and compares
two values of $\tau_y$.
Since the groups are equally large, withholding
$y$ from a given fraction of either group leaves
the same share of the population informed.

\begin{figure}[htbp]
    \centering
    \begin{tikzpicture}[font=\small,declare function={
        gain(\t,\l,\f)=50*\t/(1+\t)*(\l+\f-(0.25*\l+0.81*\f)*
            (\l/(1+\t-0.5*\l))^2);
    }]
        \definecolor{target}{RGB}{26,87,142}
        \definecolor{public}{RGB}{182,76,24}
        \definecolor{ranked}{RGB}{18,119,93}
        \tikzset{excludeL/.style={target,line width=1.1pt},
            excludeF/.style={ranked,line width=1.1pt,dash pattern=on 4pt off 2pt}}
        \node[anchor=south] at (7.24,5.93)
            {Reduction in mean squared forecast error relative to no disclosure (\%)};
        \foreach \t/\xoff/\peak/\startval/\other in
                {0.5/0/22.7/15.7/14.3,0.3/7.98/14.9/4.0/5.6}{
            \begin{scope}[xshift=\xoff cm,x=0.065cm,y=0.2cm]
                \node at (50,27) {$\tau_y=\t$};
                \foreach \v in {0,5,...,25}{
                    \draw[black!16,line width=0.3pt] (0,\v) -- (100,\v);
                    \node[anchor=east,font=\footnotesize] at (-0.8,\v) {$\v$};
                }
                \foreach \x in {0,20,...,100}{
                    \draw[black!60] (\x,0) -- ++(0,-2pt)
                        node[below,text=black,font=\footnotesize] {$\x$};
                }
                \draw[black!65] (0,25) -- (0,0) -- (100,0);
                \pgfmathsetmacro{\lstar}{(1+\t)^2/(1.5*(1+\t)+1.62)}
                \pgfmathsetmacro{\excluded}{100*(1-\lstar)}
                \draw[black!45,densely dotted] (\excluded,0) -- (\excluded,{gain(\t,\lstar,1)});
                \draw[excludeF] (0,{gain(\t,1,1)}) -- (100,{gain(\t,1,0)});
                \draw[excludeL] plot[domain=0:100,samples=121,variable=\q]
                    (\q,{gain(\t,1-\q/100,1)});
                \fill[public] (0,{gain(\t,1,1)}) circle[radius=2.1pt]
                    node[below right=1pt,yshift=-2pt,inner sep=2pt,font=\footnotesize] {$\startval$};
                \fill[target] (\excluded,{gain(\t,\lstar,1)}) circle[radius=2.1pt]
                    node[above=1.5pt,font=\footnotesize] {$\peak$};
                \fill[ranked] (\excluded,{gain(\t,1,\lstar)}) circle[radius=2pt]
                    node[below right=1pt,yshift=-1pt,inner sep=2pt,font=\footnotesize] {$\other$};
                \node at (50,-4.1) {Share of group excluded (\%)};
            \end{scope}
        }
        \fill[public] (0.70,-1.55) circle[radius=2.1pt] node[right=3pt,text=black] {Public disclosure};
        \draw[excludeL] (5.00,-1.55) -- ++(0.68,0) node[right,text=black] {Exclude leaders};
        \draw[excludeF] (9.8,-1.55) -- ++(0.68,0) node[right,text=black] {Exclude followers};
    \end{tikzpicture}
    \caption{Excluding leaders or followers in the network of Figure~\ref{figurecore}(A)
    ($w_L=0.5$, $w_F=0.9$, $\tau_x=1$).
    The vertical dotted line in each panel marks the optimal share of leaders excluded, $1-r_L^*$.}
    \label{figurelfoptimal}
\end{figure}
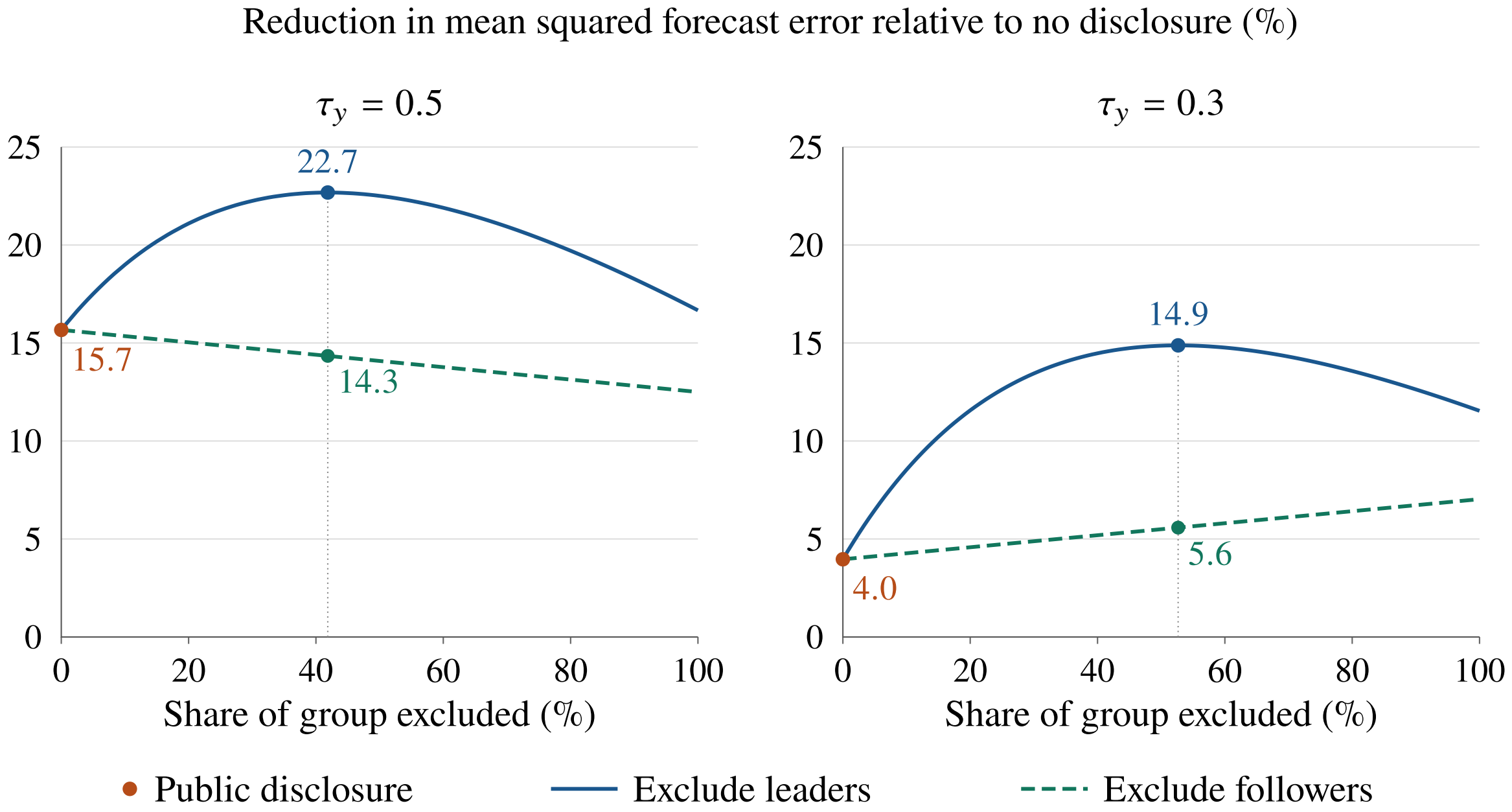

At $\tau_y=0.5$, public disclosure improves
everyone's forecast.
Excluding followers lowers welfare because they
lose this gain without affecting anyone else's
forecast.
Excluding some leaders raises welfare because the
remaining receivers gain more in forecast accuracy
than the excluded leaders lose.

At $\tau_y=0.3$, public disclosure improves leaders'
forecasts but worsens those of followers.
If all leaders receive $y$, excluding followers
now raises welfare.
The optimal policy, however, informs all followers
and only some leaders.
With fewer leaders informed, followers learn just
as much about $\theta$ as under public disclosure
but rely less on $y$ to predict leaders' forecasts.

At this lower precision, Proposition~\ref{prop:optimal-types} implies that the policymaker
informs all followers and excludes $52.7\%$ of leaders.
Relative to no disclosure, this policy reduces
mean squared forecast error by $14.9\%$, compared
with only $5.6\%$ if she excludes the same fraction
of followers.
Restricting leaders' access to $y$ turns a loss
for followers into a gain.
Their mean squared forecast error rises by $6.1\%$
under public disclosure but falls by $19.4\%$
under optimal targeting.
\end{example}

\section{Conclusion}\label{sec:conclusion}

The social value of public information depends on
whom agents wish to match.
Changing these relationships can reverse the
welfare effect of public disclosure, even when
each agent's total coordination motive and both
signal precisions remain fixed.
Mean squared centrality measures the average loss
from excess sensitivity in units of the information
gain.
When disclosure must be public, releasing the
signal at full precision is optimal if and only
if mean squared centrality is at most one.

When the policymaker can choose whom to inform, every
optimal policy uses full precision.
The relevant comparison is then between the
information gain and the marginal loss from
informing each agent.
An agent's marginal contribution to MSC
measures this loss in the same units, accounting
for both his own excess sensitivity and the
additional losses he induces in others.
It depends on whom he wishes to match and who
wishes to match him.
Public disclosure is optimal if and only if
almost every agent's marginal contribution to MSC
under that policy is at most one.

The policymaker can improve an agent's forecast without
changing the information he receives.
In the leader-follower example, withholding the
signal from some leaders leaves followers just
as well informed about the fundamental but makes
the signal less useful for predicting the leaders'
actions.
Followers therefore place less excess weight on
the signal.
In the opening example, this gain can outweigh
the loss to the excluded leaders even though they
would use the signal efficiently.
In Figure~\ref{figurelfoptimal}, when $\tau_y=0.3$,
restricting leaders' access turns a loss in forecast
accuracy for every follower into a gain.

\appendix
\setcounter{section}{1}
\setcounter{subsection}{0}
\section*{Appendix: Proofs}\label{app:proofs}
\addcontentsline{toc}{section}{Appendix: Proofs}

\begingroup
\widowpenalty=10000
\subsection{Equilibrium and comparative statics}\label{proof:equilibrium}

\begin{proof}[Proof of Proposition~\ref{propequilibrium}]
First fix $(x_i,y)$. Observing $x_i$ reduces the posterior variance of $\theta$
from $1/\tau_y$ to $1/(\tau_x+\tau_y)$.
The ratio of the two Gaussian densities, with the more precise density
in the numerator, is therefore bounded by some $C(x_i,y)<\infty$.
For $j\ne i$, the law of $x_j$ conditional on $\theta$ is the same
under both posteriors. Integrating over $x_j$ and then $\theta$ gives
\[
    \int_0^1\mathbb{E}_i[\sigma_j(\mathbf{s}_j)^2]\,dj
    \leq C(x_i,y)\int_0^1\mathbb{E}[\sigma_j(\mathbf{s}_j)^2\mid y]\,dj
    <\infty.
\]
The single index $j=i$ has measure zero. Boundedness of $W$ now gives
finite interim payoffs for every action.

\emph{Existence.}
Since $\|T\|_\infty\leq\rho<1$, iteration of \eqref{BR000} gives
\[
    b^*=(1-\gamma)\sum_{k=0}^\infty \gamma^k T^k\mathbf{1},
    \qquad
    1-\gamma\leq b_i^*\leq\frac{1-\gamma}{1-\gamma\rho}<1.
\]
The series converges uniformly to a Borel function.
Separating the term $k=0$ gives \eqref{equilibrium}.
This profile satisfies both integrability conditions and, by
\eqref{BR00}, the best-response equation \eqref{BR0}.

\emph{Uniqueness.}
Let $Z_i$ be the difference between $i$'s actions in any two equilibria.
Subtracting their best responses gives
\begin{equation}\label{eq:equilibrium-difference}
    Z_i=\int_0^1 W_d(i,j)\mathbb{E}_i[Z_j]\,dj.
\end{equation}
Fix $y$. The second integrability condition implies that
$f_i\equiv\mathbb{E}[|Z_i|\mid y]$ is integrable across agents.
Since every agent observes $y$, the triangle inequality and iterated
expectations give
\[
    f_i\leq \int_0^1 W_d(i,j)
       \mathbb{E}\bigl[|\mathbb{E}_i[Z_j]|\mid y\bigr]\,dj
    \leq (Tf)_i.
\]
The bounded kernel maps integrable functions to bounded functions.
Thus $f$ is bounded, and $\sup_i f_i\leq\rho\sup_i f_i$ forces $f_i=0$
for every $i$.

This establishes agreement for almost every private signal at each $y$.
For $j\ne i$, the density bound above implies that
$\mathbb{E}_i[Z_j]=0$ at \emph{every} $(x_i,y)$.
Equation~\eqref{eq:equilibrium-difference} then gives pointwise agreement
for every agent. Under public disclosure this argument uses only the
second integrability condition.
\end{proof}

\begin{proof}[Equilibrium under no disclosure]
An agent observing only $x_i=x$ has posterior
$\mathcal{N}(x,\tau_x^{-1})$. Conditional on $\theta$, the signals of
each $j\ne i$ are independent of $x_i$, even if $j$ observes a common signal.
The growth condition therefore gives
\[
    \int_0^1\mathbb{E}_i[\sigma_j(\mathbf{s}_j)^2]\,dj
    \leq K\mathbb{E}_i[1+\theta^2]=K(1+x^2+\tau_x^{-1}).
\]
This bound ensures finite interim payoffs. Applied to both equilibria,
it also gives, by \eqref{eq:equilibrium-difference} and Cauchy--Schwarz,
\[
    |Z_i(x)|\leq\|W_d\|_\infty
    \left(\int_0^1\mathbb{E}_i[Z_j^2]\,dj\right)^{1/2}
    \leq C(1+|x|),
\]
where $C$ is independent of $i$ and $x$.
For functions and kernels, I use the pointwise supremum norm throughout,
so $\|W_d\|_\infty=\sup_{i,j}W_d(i,j)$.

Under no disclosure, following $x_i$ is a best response to others
following their private signals because $\mathbb{E}_i[x_j]=\mathbb{E}_i[\theta]=x_i$
for $j\ne i$. To show uniqueness, put $v_i=L+|x_i|$ with $L\geq1$.
Since $x_j-x_i$ conditional on $x_i$ has mean zero and variance $2/\tau_x$,
\[
    \int_0^1 W_d(i,j)\mathbb{E}_i[v_j]\,dj
    \leq \rho\bigl(v_i+\sqrt{2/\tau_x}\bigr)\leq qv_i
\]
for some $q<1$ if $L$ is large enough.
It follows from \eqref{eq:equilibrium-difference} that the finite supremum
of $|Z_i|/v_i$ over agents and signals is at most $q$ times itself.
Hence the two equilibria coincide.
\end{proof}

\begin{proof}[Comparative statics]
Differentiating \eqref{BR000} and solving for the change in weights gives
\begin{equation}\label{eq:public-weight-derivative}
    \frac{\partial b^*}{\partial\gamma}
    =-(I-\gamma T)^{-1}(\mathbf{1}-Tb^*)\leq-(1-\rho)\mathbf{1}.
\end{equation}
Indeed, $Tb^*\leq\rho\mathbf{1}$ and the inverse is the identity
plus a sum of positive operators. Since $\gamma$ rises with $\tau_x$
and falls with $\tau_y$, the weight on $y$ moves in the opposite direction
in each comparison.
\end{proof}

\subsection{Optimal precision of public information}

\begin{proof}[Proof of Propositions~\ref{proppub} and~\ref{prop:welfare}]
Write $c_i=c_i(\gamma,W_d)$. By \eqref{equilibrium}, the forecast error is
$(m_i-\theta)+c_i(m_i-x_i)$. At each state the two differences have mean
zero and covariance $(1-\gamma)[(1-\gamma)/\tau_y-\gamma/\tau_x]=0$.
Their variances are $1/(\tau_x+\tau_y)$ and $(1-\gamma)/\tau_x$.
Thus the reduction in agent $i$'s mean squared forecast error is
\begin{equation}\label{eq:equilibrium-excess-loss}
    \frac{1}{\tau_x}-\mathbb{E}_\theta\!\left[
        \bigl(\sigma_i^*(\mathbf{s}_i)-\theta\bigr)^2
    \right]
    =\frac{1-\gamma}{\tau_x}\bigl[1-c_i^2\bigr].
\end{equation}
Integrating across agents gives \eqref{eq:delta_v}.

\emph{The choice of precision.}
For any $\tau>0$, the same calculation with $\gamma_\tau=\tau_x/(\tau_x+\tau)$
gives
\[
    V(\tau_x,\tau\mid W)-V(\tau_x,0\mid W)
    =\frac{1-\gamma_\tau}{\tau_x}\bigl[1-\mathrm{MSC}(\gamma_\tau,W_d)\bigr].
\]
The information gain increases strictly with $\tau$. Each $c_i(\gamma_\tau,W_d)$
decreases weakly, and strictly if $d_i>0$, since its series has
nonnegative coefficients and first coefficient $d_i/(1+d_i)$.
Consequently the bracket increases strictly unless $d_i=0$ almost
everywhere, in which case it equals one.

At an interior precision a negative bracket favors no disclosure.
A nonnegative bracket favors raising precision to $\tau_y$, where
the bracket is strictly positive and the information gain larger. Comparing the
endpoints gives the criterion
$\mathrm{MSC}(\gamma,W_d)\leq1$ for full precision, with a tie exactly at equality.
\end{proof}

\begin{proof}[Single crossing]
The bound $C_i^{[k]}\leq\rho^k$ gives uniform convergence for
$\delta\in[0,1]$ and $c_i(\delta,W_d)\leq\delta\rho/(1-\delta\rho)$.
Thus $\mathrm{MSC}(\delta,W_d)$ is continuous and below one at $\delta=1/2$.
By the monotonicity just proved, if $\mathrm{MSC}(1,W_d)\leq1$,
disclosure strictly raises welfare at all positive precisions.
Otherwise $\mathrm{MSC}(\gamma,W_d)=1$ has a unique root in $(1/2,1)$.
Since $\tau_y/\tau_x=(1-\gamma)/\gamma$, disclosure lowers welfare
precisely below the corresponding precision ratio in $(0,1)$.
\end{proof}

\begin{proof}[Proof of Corollary~\ref{prop:sharp-acm}]
Fix $\bar d>0$ and write $h(d)=d/(1+d)$.
By \eqref{BR000} and \eqref{equilibrium},
\[
    c_i(\gamma,W_d)=\frac{\tau_x}{\tau_y}(Tb^*)_i
    \leq \frac{\tau_x}{\tau_y}h(d_i),
\]
strictly when $d_i>0$ because $\sup_j b_j^*<1$.
The function $H$ in \eqref{eq:msc-upper} is a concave majorant of $h^2$.
Indeed,
\[
    \frac d4-h(d)^2=\frac{d(d-1)^2}{4(1+d)^2},
    \qquad (h^2)''(d)=\frac{2(1-2d)}{(1+d)^4},
\]
and the two branches meet at $d=1$ with slope $1/4$.
Squaring and integrating the bound on $c_i$ and applying Jensen's
inequality gives
\[
    \mathrm{MSC}(\gamma,W_d)
    <\left(\frac{\tau_x}{\tau_y}\right)^2\int_0^1 h(d_i)^2\,di
    \leq\left(\frac{\tau_x}{\tau_y}\right)^2 H(\bar d).
\]
For $p=\min\{\bar d,1\}$, assigning $d_i=\bar d/p$ to a mass $p$
and zero to the rest attains the second bound.

\emph{Sharpness.}
To approach both bounds at once, give a small group of leaders
a strong incentive to coordinate with one another.
For $0<\epsilon<p$, partition the population into leaders $L$, followers $F$,
and a residual group $B$ with
\[
    |L|=\epsilon^2,\qquad |F|=p-\epsilon,\qquad |B|=1-p+\epsilon-\epsilon^2>0.
\]
Set $d_i=1/\epsilon$ on $L$, $d_i=(\bar d-\epsilon)/(p-\epsilon)$ on $F$, and $d_i=0$ on $B$.
The leaders account for $\epsilon$ of the average coordination motive and the followers
for the remaining $\bar d-\epsilon$. Direct all weight toward the leaders
by setting $W_\epsilon(i,j)=d_i\mathbf{1}_L(j)/|L|$.
Agent $i$'s first-order coordination motive is $h(d_i)$.
Each successive motive is $h(1/\epsilon)$ times the preceding one, so
\[
    c_i(\gamma,(W_\epsilon)_d)=\frac{\gamma h(d_i)}{1-\gamma h(1/\epsilon)},
    \qquad
    \lim_{\epsilon\downarrow0}\mathrm{MSC}(\gamma,(W_\epsilon)_d)
    =\left(\frac{\tau_x}{\tau_y}\right)^2 p h(\bar d/p)^2
    =\left(\frac{\tau_x}{\tau_y}\right)^2 H(\bar d).
\]

\emph{The policy comparison.}
The supremum is never attained. Hence full precision is uniquely optimal
throughout the class exactly when the supremum is at most one,
or $\tau_y/\tau_x\geq\sqrt{H(\bar d)}$. At equality the gains along $W_\epsilon$
tend to zero. Below the threshold, no disclosure is uniquely optimal
for small $\epsilon$. Redirecting all weight uniformly toward $B$ keeps
every $d_i$ fixed but eliminates all higher-order coordination motives.
Then $c_i=\gamma h(d_i)<1$ for every $i$, reversing the ranking.
\end{proof}

\begin{proof}[Proof of Corollary~\ref{prop:cohesive}]
Take $S$ as in Definition~\ref{def:cohesive}.
Since $T\mathbf{1}_S\geq\varepsilon\mathbf{1}_S$ almost everywhere and
$T$ preserves order, $T^k\mathbf{1}\geq\varepsilon^k\mathbf{1}_S$
almost everywhere for every $k\geq1$. Summing over orders gives
\begin{equation}\label{inequalitycohesive}
    c_i(\gamma,W_d)\geq
    \frac{\gamma\varepsilon}{1-\gamma\varepsilon}\mathbf{1}_S(i)
    \qquad\text{almost everywhere}.
\end{equation}
Squaring and integrating gives \eqref{eq:msc-lower} since $|S|\geq\ell$.
For equality take $S=[0,\ell]$ and
\[
    W(i,j)=\frac{\varepsilon}{(1-\varepsilon)\ell}
           \mathbf{1}_S(i)\mathbf{1}_S(j).
\]
Then $T^k\mathbf{1}=\varepsilon^k\mathbf{1}_S$ for every $k\geq1$,
including when $\varepsilon=0$.

Since the minimum is attained, no disclosure is uniquely optimal
throughout the class exactly when
\[
    \ell\left(\frac{\varepsilon}{1+\tau_y/\tau_x-\varepsilon}\right)^2>1
    \quad\Longleftrightarrow\quad
    \tau_y/\tau_x<\varepsilon(1+\sqrt{\ell})-1.
\]
At equality the constructed graphon gives a tie.
\end{proof}

\begin{proof}[\nameref{rem:private-information}]
Fix $\tau_y>0$ and let $s$ denote private precision.
At $s=0$, every agent observes only $y$. The deviation
$f_i=\sigma_i(y)-y$ satisfies $f=Tf$. For each $y$, $f$ is integrable
across agents, so $Tf$ is bounded. The contraction then gives $f=0$.
Thus the vector of weights on $y$ starts at $b^*(0)=\mathbf{1}$.

For $s>0$, write $\beta_i(s)=(Tb^*(s))_i$ for the weighted response
of those whom $i$ wishes to match. By \eqref{BR000},
$b_i^*(s)=[\tau_y+s\beta_i(s)]/(s+\tau_y)$.
Relative to following $y$ alone, the reduction in mean squared forecast error is
\[
    \frac{1}{\tau_y}-\frac{b_i^*(s)^2}{\tau_y}
        -\frac{[1-b_i^*(s)]^2}{s}
    =A(s)[1-\beta_i(s)^2],
    \qquad A(s)\equiv\frac{1}{\tau_y}-\frac{1}{s+\tau_y}.
\]
The right side also gives the gain at $s=0$, namely zero.
By \eqref{eq:public-weight-derivative}, $\beta_i(s)$ is nonincreasing
and lies between zero and $\beta_i(0)=d_i/(1+d_i)<1$.
Since $A$ is strictly increasing, every agent gains.

Put $J(s)=\int_0^1\beta_i(s)^2\,di$.
For $s'>s\geq0$ the aggregate gain is
\[
    [A(s')-A(s)][1-J(s')]+A(s)[J(s)-J(s')].
\]
The second term is nonnegative. If $\bar d>0$, \eqref{eq:msc-upper} gives
\[
    J(s')=\left(\frac{\tau_y}{s'}\right)^2
    \mathrm{MSC}\!\left(\frac{s'}{s'+\tau_y},W_d\right)<H(\bar d).
\]
Thus the gain strictly exceeds the bound in \eqref{eq:private-gain}.
If $\bar d=0$, $J$ is identically zero and the bound is attained.

For sharpness when $\bar d>0$, use the same $W_\epsilon$ from the
proof of Corollary~\ref{prop:sharp-acm} at both precisions. As
$\epsilon\downarrow0$, $J$ tends to $H(\bar d)$
at every positive precision. Thus the first term tends to the bound
and the second to zero, including at $s=0$ since $A(0)=0$.
\end{proof}

\subsection{Targeted disclosure and optimal precision}\label{proof:partial}

\begin{proof}[Equilibrium and welfare under targeted disclosure]
Fix $\tau>0$ and a receiver set $R$.
For a nonreceiver, the growth bound in Appendix~\ref{proof:equilibrium}
gives finite interim payoffs. For a receiver, condition first on $z$.
The second integrability condition covers other receivers. For nonreceivers,
the growth condition gives
\[
    \int_{N\setminus R}\mathbb{E}[\sigma_j(x_j)^2\mid z]\,dj
    \leq K(1+z^2+\tau^{-1}).
\]
The posterior density bound in Appendix~\ref{proof:equilibrium}, with $z$
in place of $y$, then gives integrability conditional on $(x_i,z)$.

\emph{Equilibrium weights.}
Consider $\sigma_i^R=x_i+b_i^R(z-x_i)$, with $b_i^R=0$ off $R$.
A nonreceiver predicts $\theta$, $z$, and every other private signal
by $x_i$, so his best response is $x_i$.
For a receiver, $\mathbb{E}_i[\sigma_j^R]-m_i=\gamma_\tau b_j^R(z-x_i)$
for $j\ne i$. By \eqref{BR0},
\begin{equation}\label{BRP}
    b_i^R-(1-\gamma_\tau)=\gamma_\tau\int_R W_d(i,j)b_j^R\,dj,
    \qquad i\in R.
\end{equation}
Write $T_R f=\mathbf{1}_R T(\mathbf{1}_R f)$.
Since $\|T_R\|_\infty\leq\rho<1$, the bounded solution is
\[
    b^R=(1-\gamma_\tau)(I-\gamma_\tau T_R)^{-1}\mathbf{1}_R
        =(1-\gamma_\tau)(\mathbf{1}_R+c^R).
\]
This gives \eqref{semieqm} and satisfies both integrability conditions.

\emph{Uniqueness.}
The argument under no disclosure bounds the difference $Z_i$ between
any two equilibria by $C(1+|x_i|)$ for nonreceivers. I first extend
a linear growth bound to receivers. Put $v_i=L+\|\mathbf{s}_i\|_\infty$
with $L\geq1$. Each component of $\mathbf{s}_j$ that $i$ does not observe
has conditional mean $m_i$ if $i\in R$ and $x_i$ otherwise.
The mean is bounded in absolute value by $\|\mathbf{s}_i\|_\infty$,
and the conditional standard deviation is
at most $B=\sqrt{2/\tau_x+1/\tau}$. Since $j$ observes at most two signals,
$\mathbb{E}_i[v_j]\leq v_i+2B$. Choose $L$ large enough that
\[
    \int_N W_d(i,j)\mathbb{E}_i[v_j]\,dj\leq qv_i,
    \qquad q=\rho(1+2B/L)<1.
\]

The excess $D_i=(|Z_i|-Cv_i)_+$ vanishes off $R$.
Using $|Z_j|\leq Cv_j+D_j$ in \eqref{eq:equilibrium-difference} gives
\[
    D_i\leq\left[C(q-1)v_i+\int_R W_d(i,j)\mathbb{E}_i[D_j]\,dj\right]_+
    \leq\int_R W_d(i,j)\mathbb{E}_i[D_j]\,dj.
\]
Only receivers enter the last integral. They all observe $z$, so the
conditional argument for Proposition~\ref{propequilibrium} applies on $R$.
Specifically, $f_i=\mathbb{E}[D_i\mid z]$ is integrable and satisfies
$f\leq T_R f$. Hence $f=0$. For each receiver $i$ and each $(x_i,z)$,
absolute continuity gives $\mathbb{E}_i[D_j]=0$ for every other
receiver $j$. The preceding inequality then implies $D_i=0$
at every signal realization. Now $|Z_i|/v_i$ is bounded on the whole
population. Its supremum is at most $q$ times itself, proving uniqueness.

\emph{Welfare.}
Apply \eqref{eq:equilibrium-excess-loss} to receivers with
$(\gamma_\tau,c_i^R)$ in place of $(\gamma,c_i)$.
Nonreceivers' errors are unchanged and $c_i^R=0$ off $R$.
Integration gives \eqref{eqntarget}.
\end{proof}

\begin{proof}[Proof of Proposition~\ref{prop:optimal-precision}]
At full precision, each receiver assigns weight at most
$\|W_d\|_\infty |R|$ to other receivers. Summing over orders gives
\[
    \|c^R\|_\infty\leq
    \frac{\gamma\|W_d\|_\infty |R|}{1-\gamma\rho}.
\]
For all sufficiently small $|R|>0$, every receiver has centrality below
one. Such a policy strictly improves on no disclosure by \eqref{eqntarget}.

It remains to compare positive gains. For fixed $R$, raising precision
strictly increases the information gain and weakly lowers
$\mathrm{MSC}(\gamma_\tau,W_d^R)$ by reducing the discount factor on
each order. Hence any positive gain at an interior precision is strictly
larger at full precision with the same receivers.
\end{proof}

\subsection{Marginal contributions to MSC and optimal targeting}\label{proof:isc}

Fix full precision. For any $i,j\in N$, let $h^R(i,j)$ sum $i$'s
discounted first- and higher-order coordination motives with $j$
along paths whose intermediate agents belong to $R$,
\[
    h^R(i,j)=\gamma W_d(i,j)
    +\gamma^2\int_R W_d(i,\ell)W_d(\ell,j)\,d\ell+\cdots.
\]
The $k$th term is bounded by $\gamma\|W_d\|_\infty(\gamma\rho)^{k-1}$,
so $h^R$ is bounded uniformly in $R$. Write
\[
    u_i^R=\int_R h^R(i,j)\,dj
    =\gamma\int_R W_d(i,j)(1+c_j^R)\,dj.
\]
For $i\in R$, $u_i^R=c_i^R$. For $i\notin R$, $u_i^R$ is his
centrality if he alone joins $R$.

\begin{lemma}\label{prop:isc}
For every measurable $R\subseteq N$, the function
\[
    \psi_i^R=(u_i^R)^2+2(1+u_i^R)\int_R h^R(j,i)c_j^R\,dj
\]
satisfies Definition~\ref{def:marginal-isc} and is unique up to a null set.
For every measurable $A\subseteq R$, $\psi_i^A\leq\psi_i^R$ for almost
every $i\in N$. With $S=R\setminus A$,
\[
    \int_S\psi_i^A\,di\leq M(R)-M(A)\leq\int_S\psi_i^R\,di.
\]
The bounds differ by at most $C|S|^2$ for some $C<\infty$ independent of
$A$ and $R$. The saving $S\mapsto M(N)-M(N\setminus S)$ is
nondecreasing and submodular, and
\[
    \sup_{|S|>0}\frac{M(N)-M(N\setminus S)}{|S|}
        =\operatorname*{ess\,sup}_{i\in N}\psi_i^N.
\]
\end{lemma}

The first term in $\psi_i^R$ is $i$'s own loss if informed. The second
weights his response $1+u_i^R$ by his influence $h^R(j,i)$ on each
receiver $j$ and by the derivative $2c_j^R$ of $j$'s own loss with
respect to his centrality.

\begin{proof}
Split each path with an intermediate agent in $S$ at the last such agent.
All subsequent intermediate agents belong to $A$. Thus
\[
    h^R(i,j)-h^A(i,j)=\int_S h^R(i,\ell)h^A(\ell,j)\,d\ell.
\]
Integrating over $j\in A$ and adding $\int_S h^R(i,j)\,dj$ gives
\[
    u_i^R-u_i^A=\int_S h^R(i,j)(1+u_j^A)\,dj.
\]
Both differences are nonnegative and uniformly $O(|S|)$.
Since $c_j^A=u_j^A$ on $A$ and $c_j^R=u_j^R$ on $R$, the formula
for the marginal loss gives $\psi_i^A\leq\psi_i^R$ almost everywhere.
Substituting the second identity and applying Fubini gives
\[
    \begin{aligned}
        M(R)-M(A)
        &=\int_S (u_i^R)^2\,di+\int_A(u_j^R+u_j^A)(u_j^R-u_j^A)\,dj\\
        &=\int_S\left[(u_i^R)^2+(1+u_i^A)
            \int_A h^R(j,i)(u_j^R+u_j^A)\,dj\right]di.
    \end{aligned}
\]
Since all coordination motives are nonnegative, the integrand in
brackets lies between $\psi_i^A$ and $\psi_i^R$. For fixed $S$,
enlarging $R$ also enlarges $A$, so the integrand weakly increases.
Thus excluding $S$ saves weakly less after other agents have lost
access. This proves monotonicity and submodularity of the saving.

The two identities also imply $\|\psi^R-\psi^A\|_\infty=O(|S|)$,
since $h^R$ and $u^R$ are uniformly bounded and the extra integral
over $S$ is $O(|S|)$. Hence the bounds differ by $O(|S|^2)$.
For any measurable $S\subseteq N$, apply the bounds to $R\setminus S$
and $R\cup S$. These sets differ by $S$, and both
$\psi^{R\setminus S}$ and $\psi^{R\cup S}$ differ from $\psi^R$ by
$O(|S|)$ in the sup norm. Thus
\[
    M(R\cup S)-M(R\setminus S)=\int_S\psi_i^R\,di+O(|S|^2)
\]
uniformly in $R$ and $S$. If two functions satisfying
Definition~\ref{def:marginal-isc} differed on a set of positive mass,
one would exceed the other by some $\epsilon>0$ on a set of positive
mass. Taking arbitrarily small subsets of that set contradicts the
expansion.

\emph{The marginal test.}
Put $m=\operatorname*{ess\,sup}_{i\in N}\psi_i^N$.
The upper bound at $R=N$ gives $M(N)-M(N\setminus S)\leq m|S|$.
For every $\epsilon>0$, the set $\{i:\psi_i^N>m-\epsilon\}$ contains
groups $S$ of arbitrarily small positive mass. For each such group,
\[
    M(N)-M(N\setminus S)\geq(m-\epsilon)|S|-C|S|^2.
\]
Dividing by $|S|$ and letting $|S|$ and then $\epsilon$ tend to zero
gives the reverse bound on the supremum.
\end{proof}

\begin{proof}[Proof of Proposition~\ref{propoptimalreceiver}]
By \eqref{prop:targeting}, public disclosure is optimal exactly when
$M(N)-M(N\setminus S)\leq|S|$ for every measurable $S\subseteq N$.
By Lemma~\ref{prop:isc}, this is equivalent to $\psi_i^N\leq1$
almost everywhere.

If $R^*$ is optimal, restoring access to any measurable
$A\subseteq N\setminus R^*$ cannot raise welfare. By \eqref{eqntarget}
and Lemma~\ref{prop:isc},
\[
    |A|\leq M(R^*\cup A)-M(R^*)
    \leq\int_A\psi_i^{R^*\cup A}\,di\leq\int_A\psi_i^N\,di.
\]
Taking $A=\{i\in N:\psi_i^N<1\}\setminus R^*$ gives $|A|=0$.
\end{proof}

\emph{Panels~(A) and~(B) of Figure~\ref{figurecore}.}
All coordination weight falls uniformly on leaders of mass $1/2$.
Thus $h^N(j,i)=2c_j$ for leaders $i$ and zero for followers.
Since the two groups have equal mass, Lemma~\ref{prop:isc} gives
\[
    \psi_F^N=c_F^2,\qquad
    \psi_L^N=c_L^2+2(1+c_L)(c_L^2+c_F^2).
\]
In Panel~(A), $c_L=1/2$ and $c_F=9/10$, so
$\psi_F^N=81/100<1<343/100=\psi_L^N$.
In Panel~(B), $c_L=3/2$ and $c_F=5/6$, so
$\psi_F^N=25/36<1<611/36=\psi_L^N$.

\emph{What public disclosure reveals.}
By \eqref{equilibrium}, observing each agent's weight on $y$ at every
precision identifies $c_i=c_i(\gamma,W_d)$ as a function of $\gamma$.
This identifies the average marginal loss. Let $\mathcal{H}_N$ be the
integral operator with kernel $h^N$. Differentiating
$c=\gamma T(\mathbf{1}+c)$ gives
$\gamma\,\partial c/\partial\gamma=\mathcal{H}_N(\mathbf{1}+c)$.
Integrating the formula for $\psi_i^N$ and applying Fubini yields
\[
    \int_N\psi_i^N\,di
    =\int_N\left(c_i^2+2\gamma c_i\frac{\partial c_i}{\partial\gamma}\right)di
    =\mathrm{MSC}(\gamma,W_d)
      +\gamma\frac{\partial}{\partial\gamma}\mathrm{MSC}(\gamma,W_d).
\]
The bound $C_i^{[k]}\leq\rho^k$ justifies differentiation under the integral.

The same observations need not reveal whether to inform everyone.
Fix $D>0$ and let $W(i,j)=D\mathbf{1}_L(j)/\ell$ for $L=[0,\ell]$
with $0<\ell\leq1$. Each graphon is $D$-regular, so all agents have
the same centrality $c=\gamma w/(1-\gamma w)$, where $w=D/(1+D)$,
for every $\ell$ (Section~\ref{secequilibrium}).
At every order, coordination weight falls uniformly on $L$, so
\[
    h^N(j,i)=\frac{c}{\ell}\mathbf{1}_L(i),
    \qquad
    \psi_i^N=c^2+\frac{2c^2(1+c)}{\ell}\mathbf{1}_L(i).
\]
The average is $c^2(3+2c)$ for every $\ell$, while the maximum
rises as $\ell$ falls. Fix precisions such that $0<c<1/2$.
By Proposition~\ref{propoptimalreceiver}, public disclosure is optimal
if and only if $\ell\geq 2c^2/(1-c)$.
This cutoff lies strictly between zero and one.
Concentrating influence on fewer agents can therefore reverse the
policy choice without changing anyone's response to public disclosure.

\subsection{Targeting across types}\label{proof:types}

\begin{proof}[Existence of an optimal policy for block graphons]
The proof of Proposition~\ref{prop:optimal-precision} rules out every
precision below $\tau_y$. It suffices to maximize $G$.
Since each $N_g$ is atomless, every $\mathbf{r}\in[0,1]^n$ is feasible.

Let $D_R=\operatorname{diag}(|R_1|,\ldots,|R_n|)$, where $|R_g|=|N_g|r_g$.
By \eqref{BRP}, the vector of centralities solves
\[
    \mathbf{c}=\gamma BD_R(\mathbf{1}+\mathbf{c}),
    \qquad
    \mathbf{c}(\mathbf{r})=(I-\gamma BD_R)^{-1}\mathbf{1}-\mathbf{1}.
\]
The row sums of $\gamma BD_R$ are at most $\gamma\rho<1$, so the inverse
exists and is smooth even at $r_g=0$. There $c_g$ is the centrality of
a single additional type-$g$ receiver. Thus $G$ is smooth on the
compact cube and attains its maximum.
\end{proof}

\emph{Marginal contributions to MSC.}
For any measurable $S\subseteq N$, put $s_g=|S\cap N_g|$.
The type-$g$ receiver shares under $R\cup S$ and $R\setminus S$
differ by $s_g/|N_g|$. Since $M(R)=\sum_g |N_g|r_g-G(\mathbf{r})$,
a Taylor expansion around $\mathbf{r}$ gives
\[
    M(R\cup S)-M(R\setminus S)
    =\sum_g s_g\left[1-\frac{1}{|N_g|}
        \frac{\partial G(\mathbf{r})}{\partial r_g}\right]+O(|S|^2).
\]
The remainder is uniform since there are finitely many types of
positive mass and the second derivatives are bounded on the cube.
The sum integrates the expression in brackets over $S$.
By uniqueness in Lemma~\ref{prop:isc}, this expression equals
$\psi_i^R$ for almost every $i\in N_g$, including when $r_g=0$ or $1$.

\begin{proof}[Proof of Proposition~\ref{prop:optimal-types}]
Differentiating $G$ separates new receivers' own loss from the loss
they impose on existing receivers,
\[
    \psi_g(\mathbf{r})=c_g(\mathbf{r})^2
    +\frac{2}{|N_g|}\sum_h |R_h|c_h(\mathbf{r})
       \frac{\partial c_h(\mathbf{r})}{\partial r_g}.
\]
Since $\partial G/\partial r_g=|N_g|[1-\psi_g(\mathbf{r})]$,
the first-order conditions on the cube are exactly \eqref{eq:type-margins}.

\emph{Joint changes.}
To compare policies that change several shares, use each type's
aggregate response to $y$ in units of the posterior weight $1-\gamma$.
Write $q_g=|R_g|[1+c_g(\mathbf{r})]$. Since
$\mathbf{c}(\mathbf{r})=\gamma B\mathbf{q}$,
\begin{equation}\label{eq:type-response}
    q_g=|R_g|[1+\gamma(B\mathbf{q})_g].
\end{equation}
The feasible responses form the polytope
\[
    \mathcal{Q}=\{\mathbf{q}:0\leq q_g\leq |N_g|[1+\gamma(B\mathbf{q})_g]
                       \text{ for every }g\}.
\]
The formula for $\mathbf{c}(\mathbf{r})$ at the start of this
subsection gives a unique response vector for each share
vector. Conversely, every $\mathbf{q}\in\mathcal{Q}$ yields feasible shares
$r_g=q_g/\{|N_g|[1+\gamma(B\mathbf{q})_g]\}$, which satisfy
\eqref{eq:type-response}. Both maps are smooth.

Factoring $1-c_g^2=(1+c_g)(1-c_g)$ in $G$ gives
\begin{equation}\label{eq:type-quadratic}
    G(\mathbf{r})=\sum_g q_g[1-\gamma(B\mathbf{q})_g]
        =\mathbf{1}^\top\mathbf{q}-\gamma\mathbf{q}^\top\mathbf{S}\mathbf{q}
        \equiv F(\mathbf{q}).
\end{equation}
Only $\mathbf{S}$ enters the quadratic term because $B_{gh}$ and $B_{hg}$
both multiply $q_gq_h$. The directed weights still determine feasibility
through \eqref{eq:type-response}. Section~E of the Online Appendix uses
these two equations to compute optimal shares.

For any $\mathbf{q}+\mathbf{h}\in\mathcal{Q}$, the exact change is
\begin{equation}\label{eq:type-change}
    F(\mathbf{q}+\mathbf{h})-F(\mathbf{q})
    =(\mathbf{1}-2\gamma\mathbf{S}\mathbf{q})^\top\mathbf{h}
      -\gamma\mathbf{h}^\top\mathbf{S}\mathbf{h}.
\end{equation}
The segment $\mathbf{q}+t\mathbf{h}$, $0\leq t\leq1$, induces a feasible
path of shares. Its initial welfare derivative is the first term
in \eqref{eq:type-change}. Under \eqref{eq:type-margins} this derivative
is nonpositive, since a boundary share can move only inward.
If $\mathbf{S}$ is positive semidefinite, the second term is also
nonpositive, proving sufficiency. Positive definiteness gives strict inequality for
$\mathbf{h}\ne0$ and hence uniqueness.

At an interior policy all constraints on $\mathbf{q}$ are slack.
The linear term then vanishes at a stationary point.
If $\mathbf{S}$ has a negative eigenvalue, a small move along its
eigenvector strictly raises welfare. This proves necessity at an
interior optimum.
\end{proof}

\begin{lemma}\label{lem:boundary-types}
If $\mathbf{S}$ has $k$ negative eigenvalues counted with multiplicity,
at most $n-k$ types are partially informed at any optimum.
\end{lemma}

\begin{proof}
Suppose $m<k$ types are fully informed or excluded.
Their shares impose $m$ linear equalities on $\mathbf{q}$.
The $k$-dimensional span of the eigenvectors for negative eigenvalues
contains a nonzero direction
$\mathbf{h}$ preserving all these equalities. All other inequalities
are slack, so both $\mathbf{q}\pm\epsilon\mathbf{h}$ are feasible
for small $\epsilon>0$. By \eqref{eq:type-change}, the average gain
from these two moves is $-\gamma\epsilon^2\mathbf{h}^\top\mathbf{S}\mathbf{h}>0$.
At least one move improves welfare.
\end{proof}

\begin{proof}[Derivation for the opening example and Example~\ref{examplelfpolicy}]
Let $L$ and $F$ denote the masses of leaders and followers, respectively,
with $0<L\leq F$ and $L+F=1$. The opening example has $L<F$ and $w_L=0$.
Figures~\ref{figurecore} and~\ref{figurelfoptimal} use $L=F=1/2$.
The welfare gain in units of the information gain is
\begin{equation}\label{objectivelf}
    G(\mathbf{r})=Lr_L\bigl[1-c_L(\mathbf{r})^2\bigr]
        +Fr_F\bigl[1-c_F(\mathbf{r})^2\bigr].
\end{equation}
Write $\alpha=\gamma w_L$ and $\beta=\gamma w_F$.
Since each agent distributes his coordination weight uniformly across leaders,
\[
    c_h(\mathbf{r})
    =\gamma w_h r_L\bigl[1+c_L(\mathbf{r})\bigr]
    =\frac{\gamma w_h r_L}{1-\alpha r_L},
    \qquad h\in\{L,F\}.
\]
Differentiating \eqref{objectivelf} gives
\[
    \psi_F(\mathbf{r})=\left(\frac{\beta r_L}{1-\alpha r_L}\right)^2,
    \qquad
    1-\psi_L(\mathbf{r})
    =\frac{1-[3\alpha+2(F/L)\beta^2r_F]r_L}{(1-\alpha r_L)^3}.
\]

\emph{Whom to inform.}
Fix the mass of receivers $u=Lr_L+Fr_F$. Informing followers first
sets $r_L$ to its minimum $\ell=\max\{0,(u-F)/L\}$.
Since $L\leq F$, we have $Lr_Lr_F-(u-F)=(1-r_F)(F-Lr_L)\geq0$.
Thus $r_Lr_F\geq\ell$, with equality at $r_L=\ell$.
Substituting the centralities into
\eqref{objectivelf} gives
\[
    u-G(\mathbf{r})
    =\frac{L\alpha^2r_L^3+F\beta^2r_L(r_Lr_F)}{(1-\alpha r_L)^2}
    \geq\frac{L\alpha^2\ell^3+F\beta^2\ell^2}{(1-\alpha\ell)^2}.
\]
Thus informing followers first minimizes losses at every fixed mass.

\emph{Coverage.}
For $u\leq F$ this policy yields $G=u$.
Once all followers receive $y$, the marginal welfare gain
$1-\psi_L(r_L,1)$ has the sign of $1-[3\alpha+2(F/L)\beta^2]r_L$.
Among policies that inform followers first, welfare is therefore
uniquely maximized at
\[
    r_F^*=1,\qquad
    r_L^*=\frac{1}{\max\{1,\,3\alpha+2(F/L)\beta^2\}}.
\]
At these shares, $u>F$ and hence $\ell>0$.
The preceding inequality is then strict for $r_L>\ell$
if either motive is positive. If both vanish, everyone receives $y$.

\emph{Figure~\ref{figurecore}.}
In Panels~(A) and~(B), $(\alpha,\beta)$ equals $(1/3,3/5)$ and
$(3/5,1/3)$, respectively. The optimal leader shares are therefore
$25/43$ and $45/91$.
By \eqref{eqntarget}, the proportional reduction in mean squared
forecast error relative to no disclosure is $(1-\gamma)G(\mathbf{r})$.
Since $\gamma=2/3$ in both panels, the last two columns of
Table~\ref{tab:lf-policy} report $100G(1,1)/3$ and
$100G(r_L^*,1)/3$, respectively.

\emph{Figure~\ref{figurelfoptimal}.}
Let $x\in[0,1]$ denote the fraction of a group excluded.
The percentage reductions in mean squared forecast error relative to no disclosure are
$100(1-\gamma)G(1-x,1)$ for exclusion of leaders and
$100(1-\gamma)G(1,1-x)$ for exclusion of followers.
At $\tau_y=0.3$, $(\alpha,\beta)=(5/13,9/13)$, so $\psi_F^N=81/64>1$.
For any $r_F$, the marginal welfare gain from informing a leader
is positive at $r_L=0$ and negative at $r_L=1$.
Thus \eqref{eq:type-margins} requires
\[
    r_L^*=\frac{169}{195+162r_F^*}\leq\frac{13}{15}.
\]
Since $\psi_F(\mathbf{r})<1$ whenever $r_L<13/14$,
\eqref{eq:type-margins} also requires $r_F^*=1$, giving $r_L^*=169/357$.
A follower's centrality falls from $9/8$ to $117/292$.
His mean squared forecast error relative to its level under no disclosure is
$1-(1-\gamma)[1-c_F(\mathbf{r})^2]$ whenever he receives $y$.
\end{proof}

\begin{proof}[Optimal targeting across equally large types]
Consider a block graphon with $n\geq2$ types of equal mass.
Let the coordination motive be $a\geq0$ within types and $b\geq0$ across types.
Put $d=[a+(n-1)b]/n$ and $w=d/(1+d)$.
At a common share $x$, every receiver has centrality
$\gamma wx/(1-\gamma wx)$. By symmetry and $|N_g|=1/n$,
\[
    1-\psi_g(x\mathbf{1})=\frac{d}{dx}G(x\mathbf{1})
       =\frac{1-3\gamma wx}{(1-\gamma wx)^3}.
\]
Hence the best common share is $\bar r=1/\max\{1,3\gamma w\}$.
By Proposition~\ref{propoptimalreceiver}, public disclosure is optimal
exactly when this derivative is nonnegative at $x=1$, or $3\gamma w\leq1$.

To separate the scale and distribution of the response, put
$Q=\sum_g q_g$. Substituting $(1+d)\mathbf{S}=(a-b)I+b\mathbf{1}\mathbf{1}^\top$
into \eqref{eq:type-quadratic} gives
\[
    G(\mathbf{r})=Q-\gamma w Q^2
          -\frac{\gamma(a-b)}{1+d}\sum_g(q_g-Q/n)^2.
\]
At fixed $Q$, \eqref{eq:type-response} leaves only the common bounds
\[
    0\leq q_g\leq\frac{1+d+\gamma bQ}{n(1+d)-\gamma(a-b)}.
\]
The lower and upper bounds correspond to $r_g=0$ and $r_g=1$.
If $a>b$, equalizing responses is feasible and strictly improves on
any unequal allocation. Equal responses imply equal shares, so
$\bar r\mathbf{1}$ is uniquely optimal. If $a=b$, any set of mass $x$
gives $G(x\mathbf{1})$, uniquely maximized at $x=\bar r$.
If $a<b$, a transfer between two partially informed types from the
smaller response to the larger strictly raises welfare, with either
direction profitable in a tie. At most one type can be partially informed.

\emph{Two types.}
For $n=2$, $\gamma=5/6$, and $d=4$, informing half of each type gives
$q_1=q_2=3/8$ and $G(1/2,1/2)=3/8$. Completing the square yields
\[
    G(\mathbf{r})-G(1/2,1/2)
    =-\frac{2}{3}\left(q_1+q_2-\frac{3}{4}\right)^2
      +\frac{b-a}{12}(q_1-q_2)^2.
\]
At $(r_1,r_2)=(1,0)$, $q_1=6/(12-a)$ and $q_2=0$.
Thus $G(1,0)$ is zero at $(a,b)=(6,2)$ and $12/25$ at $(2,6)$.

At any optimum for $(a,b)=(2,6)$, at least one share is zero or one.
By symmetry, two comparisons suffice. If $r_2=0$, then $F=q_1-q_1^2/3$ on
$[0,3/5]$, with maximum $12/25$. If $r_1=1$, then $q_1=3(1+q_2)/5$ and
\[
    F=\frac{12}{25}+\frac{4q_2}{25}-\frac{124q_2^2}{75}.
\]
The maximum $15/31$ occurs at $q_2=3/62$, giving $r_2=1/17$.
Thus the optimal shares are $(1,1/17)$ and its permutation.
\end{proof}
\endgroup

\bibliography{references}

\end{document}